\documentclass[letterpaper,twocolumn,10pt]{article}
\usepackage{usenix-2020-09}

\usepackage{xurl}
\usepackage{layouts}
\usepackage[shortcuts]{extdash}
\usepackage[skip=3pt]{caption}
\usepackage{xspace}
\usepackage{graphicx}
\usepackage{tabularx}
\usepackage{booktabs}
\usepackage{balance}
\usepackage{amsmath}
\usepackage{amssymb}
\usepackage{subcaption}   %
\newcommand{\panellabel}[1]{\refstepcounter{subfigure}\label{#1}}
\DeclareCaptionFont{red}{\color{red}}
\usepackage{algorithm}
\usepackage[noend]{algpseudocode}
\usepackage[moderate,leading=normal]{savetrees}

\usepackage{titlesec}
\titleformat{\section}{\normalfont\large\bfseries}{\thesection}{1em}{}
\titleformat{\subsection}{\normalfont\large\bfseries}{\thesubsection}{1em}{}
\titlespacing*{\section}{0pt}{2.2ex plus 1ex minus .2ex}{1.0ex plus .2ex}
\titlespacing*{\subsection}{0pt}{1.0ex plus .5ex minus .2ex}{0.5ex plus .2ex}

\newlength{\stackedfloatsep}
\newcommand{\stackedfigbreak}{%
  \par\setlength{\parskip}{0pt}\nointerlineskip\vspace{\stackedfloatsep}}

\usepackage{etoolbox}
\makeatletter
\newcount\stk@id
\newdimen\stk@gap  %
\newdimen\stk@max
\def\stk@dbl#1#2{%
  \@ifundefined{stk@dblbot@#1}%
    {\expandafter\xdef\csname stk@dblbot@#1\endcsname{#2}}%
    {\ifnum#2<\csname stk@dblbot@#1\endcsname\relax
       \expandafter\xdef\csname stk@dblbot@#1\endcsname{#2}\fi}}
\def\stk@col#1#2#3{%
  \expandafter\xdef\csname stk@colpage@#1\endcsname{#2}%
  \expandafter\xdef\csname stk@coly@#1\endcsname{#3}}
\AtEndEnvironment{figure*}{\par\pdfsavepos
  \protected@write\@auxout{}{\string\stk@dbl{\thepage}{\noexpand\the\pdflastypos}}}
\def\stk@colcheck{%
  \global\advance\stk@id\@ne
  \edef\stk@thisid{\the\stk@id}%
  \pdfsavepos
  \protected@write\@auxout{}{\string\stk@col{\stk@thisid}{\thepage}{\noexpand\the\pdflastypos}}%
  \@ifundefined{stk@colpage@\stk@thisid}{}{%
    \edef\stk@p{\csname stk@colpage@\stk@thisid\endcsname}%
    \@ifundefined{stk@dblbot@\stk@p}{}{%
      \stk@gap=\numexpr\csname stk@dblbot@\stk@p\endcsname
                      -\csname stk@coly@\stk@thisid\endcsname\relax sp
      \stk@max=\dbltextfloatsep
      \advance\stk@max\gluestretch\dbltextfloatsep
      \advance\stk@max 1pt
      \ifdim\stk@gap>\stackedfloatsep\ifdim\stk@gap<\stk@max
        \advance\stk@gap-\stackedfloatsep  %
        \edef\stk@pull{\the\stk@gap}\vspace*{-\stk@pull}%
      \fi\fi}}}
\let\stk@figure\figure
\def\figure{\@ifnextchar[{\stk@figopt}{\stk@figopt[\fps@figure]}}
\def\stk@figopt[#1]{\stk@figure[#1]\stk@colcheck}
\makeatother

\newcommand{\SYSNAME}{RFold\xspace}

\newcommand{\notes}[1]{}
\renewcommand{\notes}[1]{#1} %

\begin{document}

\date{}

\title{\Large \bf \SYSNAME: Flexible ML Job placement by Co-adapting Job Shape and Cluster Topology}

\author{
  {\rm Shawn Shuoshuo Chen}\\
  ETH Zurich \& AMD
  \and
  {\rm Eric Ding}\\
  Cornell
  \and
  {\rm Ziyue Qiu}\\
  CMU
  \and
  {\rm Barry Lyu}\\
  University of Michigan
  \and
  {\rm Rachee Singh}\\
  Cornell
  \and
  {\rm Minlan Yu}\\
  Harvard
  \and
  {\rm Peter Steenkiste}\\
  CMU
  \and
  {\rm Srinivasan Seshan}\\
  CMU
} %

\maketitle

\begin{abstract}
  Allocating resources to distributed machine learning jobs in multi-tenant torus clusters must meet each job's placement and communication requirements, which are typically described using {\em shapes}.
  There is an inherent tension between minimizing network contention and maximizing cluster utilization: honoring a job's shape leaves accelerators (XPUs) stranded, while scattering the job slows its collective communication.
  We show that it is possible to achieve both goals simultaneously.

  Our proposed approach, \emph{\SYSNAME}, adapts both job shapes and the cluster topology at runtime by combining two techniques:
  (1) folding a job into homomorphic shapes that preserve its communication pattern, and
  (2) reconfiguring optical circuit switches at a finer granularity than production systems exercise today to support more diverse shapes.
  A ranking function then selects the placement that needs the least reconfiguration and leaves the least fragmentation for future jobs.
  On a hardware testbed, folding keeps training iteration time within 3.5\% of that under the ideal placement.
  On a simulated reconfigurable 3D torus of 4096 XPUs, \SYSNAME sustains an offered load 2.2--3.3$\times$ higher than that of the baselines under first-in-first-out admission and improves effective utilization by 2--3$\times$ over the baselines, even under severe failures.
\end{abstract}

\section{Introduction}

A machine learning (ML) cluster is a pool of accelerators, or XPUs, shared by
many concurrent jobs. Because these clusters are expensive, operators want to run as many jobs
as possible while minimizing contention between them. Scheduling a job involves
two decisions: admission, which decides whether to start a job and how many XPUs
to grant it, and placement, which decides which XPUs it receives. Existing ML
schedulers~\cite{optimus, gandiva, tiresias, gavel, themis, muri, synergy, sia,
lyra} focus on admission, because in a Clos-topology GPU cluster~\cite{meta-roce, alibaba-hpn} any set of XPUs
enjoys the same bandwidth and placement matters little. A Clos
fabric, however, pays for layers of switches to give every pair of XPUs full
bandwidth, whereas ML jobs communicate mostly with a few neighbors in regular
patterns that cheaper, directly connected topologies can serve. As cluster designs move
away from Clos, placement becomes a first-order problem: a poor placement both
strands resources and slows jobs down.

Torus-based ML clusters are now deployed in production~\cite{tpuv4, trainium2}.
A torus connects each XPU directly to its neighbors instead of through switches,
so it is cheaper to build than a switched topology, scales with minimal
rewiring, and matches the near-neighbor communication of ML workloads. The catch
is that only neighboring XPUs communicate at full, non-blocking bandwidth.
Traffic between distant XPUs is forwarded through intermediate XPUs and competes
for their links, so a job's performance depends on where it is placed.

Existing torus placement policies take one of two approaches, and each fails in
a different way. Shape-aware policies such as FirstFit~\cite{firstfit} place a
job only on a contiguous region that matches its cuboid shape
(\S\ref{sec:rfold-background}). The job then runs without contention, but
because jobs of varying sizes arrive and complete asynchronously, the shape
constraint strands idle XPUs between allocations. A new job may wait in the
queue even though enough XPUs are free, and because ML jobs run for long
periods, that wait is costly. Shape-agnostic policies~\cite{noncontiguous, sfc}
instead give a job nearby but not necessarily contiguous XPUs. They keep
utilization high but scatter a job's ranks, so its collectives contend with
other jobs on shared links and its job completion time (JCT) grows. On a Google Tensor
Processing Unit (TPU) testbed, sharing a single link with another job lengthened a job's
communication time by 35\% (\S\ref{sec:rfold-motivation}). On a static
torus, a placement policy must therefore trade contention against
fragmentation.

We observe that both sides of this trade can be relaxed. First, ML
communication patterns are regular and rearrangeable. A job's collectives need
rings along each parallelism dimension, not one particular cuboid, so its
logical shape can be mapped onto several physical shapes without slowing it
down. This insight yields \emph{folding}, which rewrites a job's shape into
equivalent shapes that are easier to place. Second, the topology need not be
fixed. Optical circuit switches (OCSes)~\cite{apollo, pipswitch}, first
deployed in TPU v4 clusters~\cite{tpuv4} and still used in Google's current,
eighth-generation TPUs~\cite{tpu8}, can rewire the links between cubes of
XPUs at runtime, so the fabric can be \emph{reconfigured} to fit the job.

\SYSNAME combines the two: folding changes the job to fit the fabric, and
reconfiguration changes the fabric to fit the job. For each arriving job,
\SYSNAME enumerates the homomorphic variants of its shape, generates both
contiguous and OCS-connected placements for every variant, and commits to the
placement that fragments the fewest idle cubes, because idle cubes are what
future jobs draw on. Ties are broken by the number of cubes used and then by
communication quality. Prior torus schedulers treat the
topology as fixed and cannot generate the OCS-connected placements that let
\SYSNAME escape the trade.

We evaluate \SYSNAME on a small hardware testbed and, at cluster scale, in
simulation driven by synthetic traces modeled on five public ML cluster traces.
In simulation, we compare it against FirstFit and four shape-agnostic policies
across offered loads, admission policies, failure rates, and workload patterns.
Across these conditions, \SYSNAME sustains the highest load before saturating
and delivers the shortest average JCT at nearly every load we sweep.

In summary, this paper makes the following contributions:
\begin{itemize}
  \item Using measurements on real TPU hardware and simulation, we show that
    suboptimal job placements lead to different degrees of performance
    degradation (\S\ref{sec:rfold-motivation}).
  \item We design \SYSNAME, which combines folding and OCS reconfiguration to
    enable more flexible job placement (\S\ref{sec:rfold-design}).
  \item We implement \SYSNAME and evaluate it on both a small hardware testbed
    and an extended Astra-sim simulator~\cite{astrasim, astrasim2}, comparing
    it with baseline admission and placement policies
    (\S\ref{sec:rfold-eval}).
  \item We will open-source the extended Astra-sim simulator and our
    implementations of \SYSNAME and the baseline policies.
\end{itemize}

\section{Background} \label{sec:rfold-background}

\subsection{ML communication pattern} \label{sec:rfold-bg-comm}

Distributed ML training combines three parallelization strategies.\footnote{Expert
parallelism~\cite{gshard} has also been proposed, but is not our focus in
this paper. We discuss it in \S\ref{sec:rfold-discussion}.} Data
parallelism (DP) shards the input mini-batch across model replicas, while tensor
parallelism (TP) and pipeline parallelism (PP) shard the model itself when it
does not fit on one XPU. Parallelization planners~\cite{flexflow, tofu, alpa,
mist} choose the degree of each strategy, and the resulting plan can be expressed as a job
\emph{shape}. For example, a 4$\times$6$\times$1 job shards its model across six
XPUs (six-way TP) and replicates it four times (four-way DP). It runs two
independent communication phases: six parallel AllReduce operations synchronize
gradients across the four replicas of each shard, and four parallel AllReduce
operations synchronize the six shards of each replica~\cite{nccl, swing}.
Similarly, an 18$\times$1$\times$1 shape is DP-only, and 4$\times$4$\times$4
combines DP, TP, and PP. Compared with DP and PP, TP moves
the most data and is the most latency-critical~\cite{megatron-lm}.

Each of these collectives is realized as a ring over the XPUs of one
parallelism dimension~\cite{nccl, swing}: an XPU sends only to the next member
of its ring and receives only from the previous one. When every dimension of a
job's shape aligns with a torus axis, every ring closes over direct links and
runs at full bandwidth. When the shape is scattered or misaligned, the same ring
traffic detours through intermediate XPUs and competes for their links.

\begin{figure}[t]
  \centering
  \includegraphics[width=3.33in,alt={Diagram of a 3D torus cluster built from reconfigurable cubes.}]{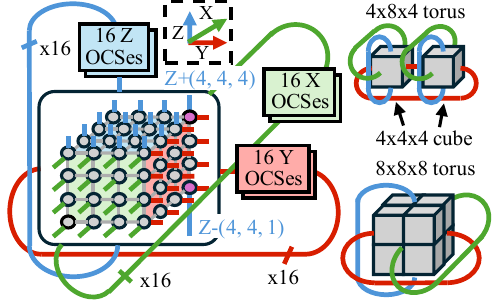}
  \caption{A 3D torus cluster (Google TPU v4) built from 4$\times$4$\times$4
    reconfigurable cubes.}
  \label{fig:torus}
\end{figure}

\subsection{Reconfigurable torus} \label{sec:rfold-bg-torus}

A torus connects each XPU directly to its neighbor along every dimension, and
wrap-around links close each row into a ring. Neighboring XPUs communicate at
full, non-blocking bandwidth, whereas traffic between non-adjacent XPUs is
forwarded hop by hop, conventionally along dimension-order routes~\cite{dor}. A
ring collective laid along a full torus dimension therefore uses only direct
links. A job that spans only part of a dimension gets an open line instead,
because the wrap-around link closes only the full dimension, so the ring's
closing step must travel back across the line.

A statically wired torus fixes its topology, diameter, and dimension sizes. The
Google TPU v4 cluster~\cite{tpuv4, resiliency_at_scale} instead builds a
4096-XPU torus from 64 hardwired cubes and uses OCSes to reconfigure the links
between them. As Figure~\ref{fig:torus} shows, each cube contains
4$\times$4$\times$4 XPUs with six ports per XPU. The ports on each pair of
opposite faces connect to a group of 16 OCSes, and two opposing ports at the
same position connect to the same OCS. For example, port Z+ of XPU
$(4, 4, 4)$ and port Z$-$ of XPU $(4, 4, 1)$ share a
Z-dimension OCS. An
OCS can connect a face port either to the opposite port of the same cube,
forming a wrap-around link, or to the port at the same position on another
cube, joining cubes into larger tori such as 4$\times$8$\times$4 or
8$\times$8$\times$8.

Reconfiguration thus lets the same cubes be wired into different torus shapes,
but within limits. Only face ports can be rewired, a face port can reach only
the same position on another cube, and the OCS port count bounds how finely
the torus can be divided into cubes. The placement algorithm of
\S\ref{sec:rfold-design} is designed around these limits.

While the OCS hardware allows each face XPU to be connected to another cube
independently, current production systems such as TPU
clusters~\cite{resiliency_at_scale} only reconfigure at the whole cube
granularity, that is, all TPUs on the same face must connect to a
same cube. The cube
is therefore the smallest unit the scheduler can move.

\subsection{Job scheduling} \label{sec:rfold-bg-sched}

Job scheduling comprises two decisions: admission, which chooses when to start
a job and how many XPUs to grant it, and placement, which chooses which XPUs it
receives. In a Clos cluster, any set of XPUs has the same bandwidth to any
other, so placement barely matters and schedulers concentrate on admission. On
a torus, the same allocation can run well or badly depending only on where it
lands, so placement becomes the harder problem and is the focus of this paper.
We treat admission as a policy that sits above placement and study it only
where the two interact.

Placement policies fall into two families. Shape-agnostic policies give a job
any free XPUs. They keep utilization high but scatter the job's ranks, so its
collectives contend on shared links. Shape-aware policies place a job on a
compact, well-aligned region. They avoid contention but are restrictive: when no
free region of the right shape exists, the job waits even though enough XPUs sit
idle elsewhere. This tension between contention and fragmentation is the central
difficulty this paper addresses.

\section{Motivation} \label{sec:rfold-motivation}

\begin{figure}[t]
  \centering
  \includegraphics[width=\columnwidth,alt={Line chart of the job completion time slowdown experienced by jobs under different placement policies, as the job grows from 4 to 4096 nodes.}]{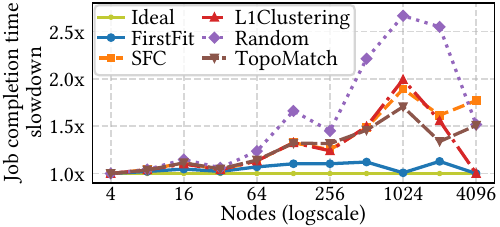}
  \caption{Contention experienced by jobs under different placement policies in a static 16$\times$16$\times$16 torus.}
  \label{fig:static-contention}
\end{figure}

Since a torus makes job placement an important and challenging problem, we first
quantify the impact of suboptimal placement with experiments on a TPU v2
instance on Google Cloud. We find that a two-TPU ML job placed on the diagonal line of a
2$\times$2 grid (non-ideal) spends 17\% longer in communication than one placed
on a row (ideal). When we place two identical two-TPU jobs on the two diagonal
lines, forcing them to compete for a common link, communication time grows by
35\% compared to a single job in the same diagonal configuration. Doubling (or
tripling) one job's communication load raises the other job's communication
time by 95\% (or 186\%). These results show that the degradation caused by
suboptimal placement is unpredictable and can be very significant. The culprit is dimension-order routing: a job whose XPUs are
spread across non-adjacent positions must forward its collective traffic
through intermediate nodes, so every link it shares with another job becomes a
point of contention whose cost compounds as the competing load grows.

The TPU study isolates a single pair of jobs; Figure~\ref{fig:static-contention}
uses the Astra-sim simulator~\cite{astrasim, astrasim2} to answer the question of
how different placement strategies contribute to this contention at cluster
scale. We increase the size of a main job under observation from 4 nodes to 4096 nodes and
fill the rest of the torus with 2$\times$2$\times$1 background jobs. In the ideal case, the main job runs with no
background jobs at all, and hence faces no competing traffic. The five
baselines we use, here and throughout the evaluation (\S\ref{sec:rfold-eval}), fall into two
families, and we introduce them once here for reference.

The shape-agnostic policies place a job on nearby (or arbitrary)
XPUs without guaranteeing an allocation that matches the requested
shape. Space-filling curve (SFC)~\cite{sfc}, the default in SLURM and ALPS~\cite{alps},
packs each job into a contiguous segment of a Hilbert curve traced through the
torus. L1Clustering~\cite{mc1x1} greedily gathers the nearest free XPUs around
a seed node. TopoMatch~\cite{topomatch} embeds the job's communication graph
onto the torus to minimize aggregate communication cost. Random, a worst-case
reference, assigns each job arbitrary free XPUs.

The shape-aware family instead requires that an allocation reproduce the
job's logical shape exactly. A representative is FirstFit~\cite{firstfit},
which scans the torus and takes the first contiguous region that matches the
shape; a job it places is nearly contention-free, but the constraint is stringent
enough that it often finds no fit even when ample XPUs sit idle elsewhere.

None of these policies can reshape the underlying fabric, and for the
shape-agnostic family that is decisive: a statically wired torus cannot
always supply the ring that a job's logical shape assumes, and the surplus
traffic spills onto links shared with the background jobs. The trend is evident
in Figure~\ref{fig:static-contention}. As the main job grows and occupies more
of the cluster, it contends with more background traffic, and its JCT slowdown
relative to the ideal placement climbs to as much as 2.5$\times$--3$\times$.
This performance gap is the penalty of suboptimal job placement.

FirstFit is the exception in this figure. It stays
within 13\% of ideal across the sweep, because it keeps most of its traffic on its own links. The 13\% gap
comes from the static wiring: a job whose size in some dimension is less than 16 does
not get a wrap-around link to close its ring in that dimension. Traffic on that dimension must
travel a multi-hop path over links shared with the background jobs,
which is where the remaining contention arises. This experiment, however, captures only a simple one-shot placement. As jobs of
different durations arrive and complete, the contention a job faces changes
constantly, which is the regime \S\ref{sec:rfold-eval} measures.

\section{Design of \SYSNAME} \label{sec:rfold-design}

\begin{figure}[t]
  \centering
  \includegraphics[width=3.33in,alt={FlexPlacer controller workflow with shape enumeration, placement search, candidate ranking, scatter fallback, OCS controller, and communication backend.}]{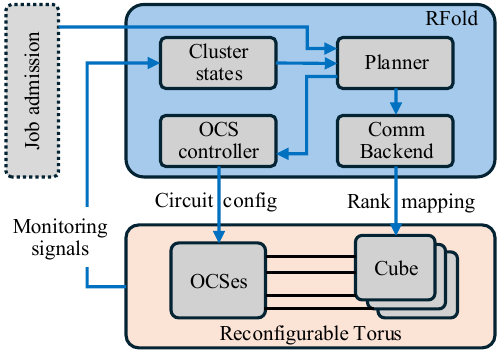}
  \caption{\SYSNAME system architecture.}
  \label{fig:system-architecture}
\end{figure}

We now introduce \SYSNAME, a resource allocation scheme that avoids network
contention while reducing fragmentation. \SYSNAME treats the cluster topology as an adjustable resource rather than a fixed one. Its goal
follows from the tension identified in \S\ref{sec:rfold-bg-sched}: place every job
on a compact, well-aligned region so that its collective traffic stays fast,
while leaving the unused capacity in shapes that later jobs can still occupy. On a
static torus these two aims pull against each other, because the only way to keep
a job compact is to find a contiguous region of exactly the right shape, and such
regions grow scarce as the cluster fills. \SYSNAME eases the conflict by changing
what ``the right shape'' means and, when needed, by changing the topology itself.
\SYSNAME relies on two complementary techniques: folding
(\S\ref{sec:design_folding}) and reconfiguration (\S\ref{sec:design_reconfig}).
\S\ref{sec:design_algorithm} provides a high-level overview of the
\SYSNAME placement algorithm. Figure~\ref{fig:system-architecture} shows the overall system architecture.

\subsection{Folding}
\label{sec:design_folding}

Folding changes the job shape to make the job easier to place, given the
existing topology and resource availability. Thus, it complements the
reconfiguration of \S\ref{sec:design_reconfig}. It is worth
noting that rotation~\cite{satoshi, epstein} is a widely used technique in
multi-dimensional bin packing. When placing a job within a 3D torus, rotation
offers $3!=6$ distinct placement options while preserving the job shape. We
assume rotation is a default behavior incorporated into all placement policies
and is therefore not considered a specific aspect of folding.

\begin{figure*}[th]
  \centering
  \includegraphics[width=\textwidth,alt={Diagram demonstrating reconfiguration and 1D, 2D and 3D job folding in a 3D torus.}]{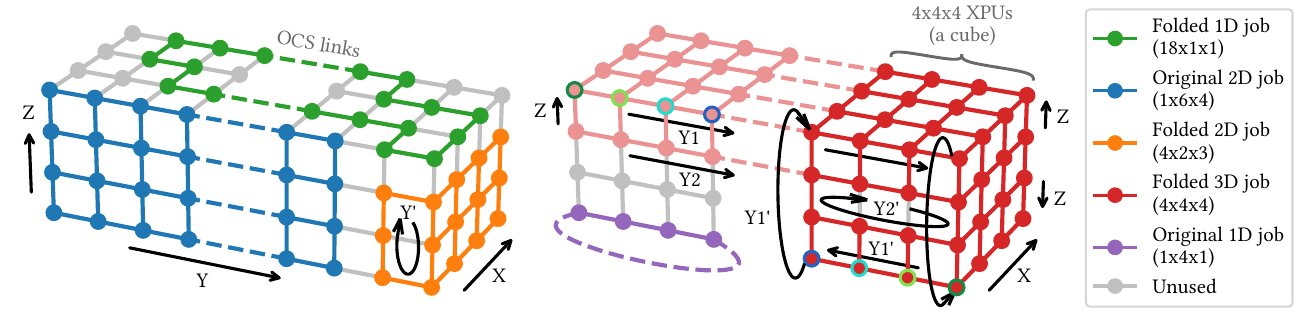}
  \caption{Demonstration of reconfiguration and 1D/2D/3D job folding in a 3D torus.
    Each 4$\times$4$\times$4 cube is connected to OCSes, with wrap-around links (not
    displayed) to itself on the X and Z axes, and to the other cube on the Y axis.}
  \label{fig:folding_demo}
\end{figure*}

When a job arrives, folding is invoked to find all the shape
variants homomorphic to the original requested shape. An original shape
can be folded to another shape as long as the communication pattern can be
faithfully mapped onto the new shape. Since jobs in a 3D torus usually
communicate in one, two, or all three dimensions, they are henceforth referred
to as 1D/2D/3D (shaped) jobs. We illustrate how folding works for these jobs
using the examples in Figure~\ref{fig:folding_demo}.

\textbf{1D folding.} 1D jobs have a shape of A$\times$1$\times$1, which
indicates that the communication happens between A XPUs along a one-dimensional
ring (e.g., data-parallel only). A na\"ive placement would allocate A XPUs along a straight line for these jobs. If A
is not a multiple of cube size N, these jobs do not get wrap-around links. However, shape
A$\times$1$\times$1 does not necessarily require all A XPUs to be placed on the
same dimension. Rather, these A XPUs can be arbitrarily allocated as long as
they form a cycle. Therefore, 1D folding aims to find a
simple cycle of length A given the grid graph of currently available XPUs.

As an example, the green job in Figure~\ref{fig:folding_demo} (left) is a 1D job
of shape 18$\times$1$\times$1. There are only two available 4$\times$4$\times$4
cubes and they are reconfigured to form a larger 4$\times$8$\times$4 3D torus.
No single dimension in this torus can provide 18 consecutive XPUs. With folding,
we are able to find 18 scattered XPUs forming a cycle to meet the job shape
requirement. Note that 1D jobs can be folded to 2D and 3D in the same way. The only requirement is to
find an A-XPU cycle.

\textbf{2D folding.} 2D jobs (of shape A$\times$B$\times$1) manifest a
two-dimensional communication pattern, e.g., DP along one dimension and TP
along the other dimension. For instance, the blue job in
Figure~\ref{fig:folding_demo} is a 2D job of shape 1$\times$6$\times$4, which
requires the XPUs to communicate along the Y and Z dimensions. Though this 2D
job can be placed as shown, it leads to two issues: (1) The 6 XPUs along the Y
dimension are not a multiple of 4, so there is no wrap-around link. (2) There is
resource fragmentation along the X dimension. The remaining 3 XPUs along the X
dimension are unable to serve jobs of even shape sizes, which are nearly all
jobs.

Folding can mitigate these two issues. Specifically, we can fold the original 2D
job to a 3D job of shape 4$\times$2$\times$3 (orange job). This is feasible
because shape 1$\times$6$\times$4 is graph-homomorphic to shape
4$\times$2$\times$3. Communication along the Z dimension in the original 2D job
can be mapped to communication along the X dimension in the folded 3D job.
Communication along the Y dimension in the original 2D job now becomes
communication along the Y' direction (circular). This is how folding forms a
cycle for non-multiple-of-4 shape sizes even if there is no wrap-around link.
This technique is applicable to most jobs with even shape
sizes.

\textbf{3D folding.} True 3D jobs have shape sizes greater than 1 in all three
dimensions, and communicate in all dimensions. This characteristic makes them
the least ``foldable'' compared to 1D and 2D jobs. Without loss of generality,
it is easy to fold an M-dimensional job to a higher dimensional torus because
communication can use the extra dimension(s) to avoid contention. But folding an M-dimensional job in an M-dimensional torus is
non-trivial.

Nonetheless, certain 3D jobs can be folded, such as the red 3D job in
Figure~\ref{fig:folding_demo} (right). To place the original 4$\times$8$\times$2 job as is, half of the job will be placed
in the left cube and the other half in the right cube. Through folding, the entire job can be
placed in one single 4$\times$4$\times$4 cube.
Essentially, the left half of the job (light red) is folded to the bottom half
of the right cube, where the colored circles mark the one-to-one
correspondence between the XPUs before and after folding. The original shape 4$\times$8$\times$2 is homomorphic to the folded shape
4$\times$4$\times$4 with a specific mapping: communication
along the X and Z dimensions remains unchanged, but communication along the Y
dimension is mapped differently for the two layers of the original job shape. We label them Y1 and Y2. Y2 is mapped to
Y2' (circular), whereas for communication along Y1, we cannot find a direct
cycle like Y2'. So we take advantage of the wrap-around
links and map Y1 to Y1'. The XPUs on the top and bottom layers first
communicate along the Y dimension, then use the wrap-around links to communicate
with each other without traversing the middle two layers.

Note that a job of shape 4$\times$8$\times$3 cannot be folded to
4$\times$4$\times$6 in the same way because only the innermost two layers and
the outermost two layers can form a cycle to communicate. In the case of
4$\times$8$\times$3, the middle layer cannot be mapped to any cycle in the
4$\times$4$\times$6 shape. Overall, jobs can be ranked by their ``foldability'' in the following order:
1D$>$2D$>$3D.

\subsection{Reconfiguration}
\label{sec:design_reconfig}
A static torus is commonly constructed with an equal number of XPUs in every
dimension. For example, a 4096-XPU cluster would be built as
16$\times$16$\times$16. The static nature of this design limits the job shapes
that can be supported. Consider a job that requires 4$\times$4$\times$32 XPUs.
While the total number of XPUs required can be met, with the shape constraint,
this job can never be placed because one of its dimensions exceeds the maximum
dimension size of the torus (32$>$16).
A cube-based reconfigurable torus (\S\ref{sec:rfold-background}) makes placing
this job feasible as it can adapt the runtime topology to join eight
4$\times$4$\times$4 cubes to accommodate the dimension of size 32.

Placing otherwise-unplaceable shapes is the first of three advantages over a
static torus. The second is wrap-around links. A ring collective needs its two
ends joined, and on a static torus that closing link exists only when the job
spans an entire dimension, whereas here any job whose sides are multiples of
the cube side can close its rings through the OCS. The third is defragmentation
and failure handling. Since the OCS decides at runtime which cubes are
adjacent, cubes freed by departing jobs can be rejoined into a fresh contiguous
region instead of being stranded as scattered holes, and a cube lost to a
hardware fault can be swapped for a spare while the remaining cubes keep their
positions.

\SYSNAME differs from how topology reconfiguration is used in today's production
deployments in three ways.
First, it reconfigures at a finer granularity. A TPU cluster switches a whole
face at a time (\S\ref{sec:rfold-bg-torus}), so the cube is the smallest unit
it can rewire. A job requests a slice and the scheduler must hand it a set of
whole cubes whose faces can be wired into the requested shape.\footnote{A job that wants non-whole-cube shapes may request only one of
four sub-cube shapes~\cite{gcp-tpuv4-docs}.} This constraint prevents the
cluster from supporting a diverse set of job shapes.
While limiting the shapes a job may request minimizes
fragmentation, it forces users to round their jobs
up or down to an admissible shape, which is costly for two reasons: (a) Some
parallelism dimensions cannot be rounded arbitrarily,
e.g., the TP degree must evenly divide the number of attention heads, so a
model with 12 heads can use a TP degree of 4 or 6, but not 8. (b) Running a job on more TPUs does not yield a
proportional speedup, because of Amdahl's law. Hence, this work aims to support all feasible
shapes.

Supporting more shapes naturally requires finer-grained
reconfiguration. Consider a multi-tenant environment,
where stranded capacity accumulates over time. A cluster can hold enough idle TPUs to serve a
waiting job, yet have them scattered over many cubes, each of which is
still partly occupied by another job. The idle TPUs cannot be
joined into one large contiguous chunk because doing so under the current setting would require
rewiring
all the OCS links on the cube face, including those that the busy TPUs on the
same face still rely on. Finer-grained
reconfiguration, on the other hand, relaxes the alignment requirement. See
Figure~\ref{fig:folding_demo} for how OCS links are established only between
certain XPUs on a cube face (green and blue jobs), and how some XPUs have
wrap-around links rather than links to the peer cube (purple job). This lets \SYSNAME draw
idle XPUs from wherever they sit and wire them into the requested topology
directly, so fragmented capacity is far less likely to turn
into queueing delay.

Second, \SYSNAME does not treat reconfiguration as a standalone operation, but
combines it with folding to achieve a performance better than reconfiguration
alone.
TPU clusters are fixed on a certain cube size, e.g.,
4$\times$4$\times$4. There is no reconfigurability within the cube. A shape that is not a
multiple of four, for example 4$\times$4$\times$34, leaves at least one cube
partly idle. In other words, reconfiguration cannot completely eliminate
fragmentation because of the cube size limitation. Ideally, smaller cubes such as
1$\times$1$\times$1 would remove that
inefficiency. But if all torus links are OCS links, the OCSes would quickly run
out of ports, and the torus will not be scalable. So 4$\times$4$\times$4 cubes, which are practical with
current technology, are a compromise on performance and utilization. \SYSNAME leverages folding to
bypass this constraint, which also allows \SYSNAME to effectively work on torus
clusters with cube sizes larger than 4$\times$4$\times$4 while still being able
to reclaim the performance left on the table.
\S\ref{sec:rfold-reconfig} examines this in depth.

Third, topology reconfiguration of the TPU clusters focuses on what
allocation one job can receive, but not how the remaining capacity affects
future jobs and the overall cluster resource utilization as jobs arrive and
depart. Our proposal \SYSNAME addresses fragmentation in a multi-tenant
environment. Rather than stopping at the first feasible
reconfiguration plan that can host the job, \SYSNAME enumerates the plans that
folding and reconfiguration together make available, scores each plan by how many idle
cubes it would occupy, and commits to the plan that leaves the cluster in
the best state for the future jobs. The
ranking and plan selection are what turn reconfiguration from a per-job mechanism into a
multi-tenant policy, which \S\ref{sec:design_algorithm} discusses in more
detail.

\subsection{Placement algorithm}
\label{sec:design_algorithm}

\S\ref{sec:design_folding} and \S\ref{sec:design_reconfig} describe
folding and reconfiguration as separate capabilities. This subsection ties them
into a complete placement algorithm. When a job arrives, folding enumerates its
shape variants, and each variant is evaluated to make sure reconfiguration
supports it. The variant that requires the least reconfiguration and packs most
tightly is chosen and committed, under a ranking that we define next.
Algorithm~\ref{alg:rfold} presents the high-level structure of the \SYSNAME
policy.

\providecommand{\acomment}[1]{\ // #1}

\begin{algorithm}[t]
\caption{\textsc{\SYSNAME}(job, freeXPUs, canRelax,\protect\newline
waitThreshold): place a given job onto the set of freeXPUs.}
\label{alg:rfold}
\begin{algorithmic}[1]

\State $C = \varnothing$ \acomment{initialize candidate set}\label{alg:init}
\State stretch $= 1$, step $= 1$, maxStretch $= 2$
\State $S = \{$\textit{job}.shape$\} \cup \textsc{Folding}(\textit{job}.shape)$
\If{$|$freeXPUs$|$ $<$ \textsc{SizeOf}(\textit{job}.shape)}
  \State \Return \textsc{Defer} \acomment{wait for enough XPUs}
\EndIf
\If{\textbf{not} \textsc{PlaceableOnIdleTorus}($s$) for all $s \in S$}
  \State \Return \textsc{Drop}\label{alg:drop-check}
\EndIf
\For{\textit{shape} $\in S$}\label{alg:strict}
    \State $C \mathrel{+}=$
           \textsc{PlaceOneCube}(\textit{shape}, freeXPUs, stretch)
    \State $C \mathrel{+}=$
           \textsc{PlaceMultiCube}(\textit{shape}, freeXPUs, stretch)\label{alg:strict-end}
\EndFor
\If{$C \neq \varnothing$}\label{alg:select}
    \State $\mathit{placement}_{\mathit{best}} = \arg\min_{p\,\in\,C} \textsc{Rank}(p)$
    \State \textsc{ReconfigureOcs}($\mathit{placement}_{\mathit{best}}$)
    \State \Return \textsc{Placed}\label{alg:placed}
\EndIf

\While{canRelax \textbf{and} job.waitTime $\ge$ waitThreshold}\label{alg:relax}
  \State stretch $\mathrel{+}=$ step $/\ \textsc{TotalNumEdges}(\textit{job}.shape)$
  \If{stretch $\ge$ maxStretch}\label{alg:relax-cap}
    \State \Return \textsc{Defer}
  \EndIf
  \For{\textit{shape} $\in S$}
    \State $C \mathrel{+}=$ \textsc{PlaceMultiCube}(\textit{shape}, freeXPUs, stretch)
  \EndFor
  \If{$C \neq \varnothing$}
    \State $\mathit{placement}_{\mathit{best}} = \arg\min_{p\,\in\,C} \textsc{Rank}(p)$
    \State \textsc{ReconfigureOcs}($\mathit{placement}_{\mathit{best}}$)
    \State \Return \textsc{Placed}\label{alg:relax-end}
  \EndIf
\EndWhile

\State \Return \textsc{Drop}\label{alg:drop-final}
\Statex
\Function{Rank}{placement}\label{alg:rank}
  \State cubes $=$ \textsc{CubesTouched}(placement)
  \State frag $= |\{b \in \text{cubes} :$ \textsc{WasIdle}($b$)
  \Statex \hspace{3em}\textbf{and not} \textsc{FullyUsed}($b$,\ placement)$\}|$
  \State $E = \textsc{CommEdges}(\text{job.shape})$
  \State $\mathit{stretch}_{\mathit{avg}} =$
  \Statex \hspace{3em}$\dfrac{1}{|E|} \sum_{(u,v) \in E} \textsc{EdgeStretch}(u,\ v,\ \text{placement})$
  \State \Return ($|\text{placement.ocsLinks}|$, frag, $\mathit{stretch}_{\mathit{avg}}$)\label{alg:rank-end}
\EndFunction
\end{algorithmic}
\end{algorithm}

\textbf{Setup and early exits (lines~\ref{alg:init}--\ref{alg:drop-check}).}
\SYSNAME starts with an empty candidate set and a $\mathit{stretch}$ of 1, which requires
every communication edge of the job to map to a one-hop link. It also fixes
$\mathit{maxStretch}$, the user-supplied cap on how far relaxation may later grow the
$\mathit{stretch}$; we use 2, i.e., at most a two-hop path per edge on average.
Folding then
produces $S$, the requested shape together with every graph homomorphic shape it can
be re-shaped into (e.g., $1{\times}1{\times}6 \rightarrow 2{\times}3{\times}1$),
so a job whose requested shape fits nowhere may still fit after deformation. Two
cheap checks follow. If fewer XPUs are free than the job needs, no search can
succeed, so the job is deferred until other jobs depart. If no shape in $S$ fits
even on an empty torus, the job can never be placed and is dropped. Without this
check, a permanently impossible job would wait forever and, under
first-come-first-served admission, stall the entire cluster behind it.

\textbf{Strict search (lines~\ref{alg:strict}--\ref{alg:strict-end}).} Every
shape in $S$ is probed by two searches that feed one candidate pool as equals.
\textsc{PlaceOneCube} looks for a solid free region inside a single cube, trying
every rotation of the shape at every position, and needs no reconfiguration.
\textsc{PlaceMultiCube} cuts the shape into cube-sized tiles and packs them into
the free space, where a tile may land in any cube at any offset and several
tiles, of this job or of jobs already running, may share one cube; the OCS then
joins the tiles. This second search is the capability folding lacks: it places
jobs whose sides do not divide the torus axes, jobs longer than an axis, and
jobs arriving to a fragmented or partially failed fabric.

\textbf{Selection and commit (lines~\ref{alg:select}--\ref{alg:placed}).} If any
candidate exists, \SYSNAME picks the one that minimizes \textsc{Rank} and
installs it by rewiring the OCSes where needed, so communication quality becomes a
property of the fabric rather than of routing luck. \textsc{Rank}
(lines~\ref{alg:rank}--\ref{alg:rank-end}) returns three numbers that are
compared lexicographically, so each decides only among candidates that tie on
the ones before it. The first is the number of
OCS links the placement must rewire; fewer rewired links disturb the fabric less
and leave more precious OCS links free for later jobs. The second, $\mathit{frag}$, counts
cubes that were fully idle before the placement and are left only partially
occupied after it. Idle cubes are what every future job draws on, so a placement
that consumes whole cubes, or adds to cubes that are already fragmented, is
preferred over one that breaks a clean cube open. The third,
$\mathit{stretch}_{\mathit{avg}}$, is the average number of hops over the job's
communication edges, which is 1 for a placement homomorphic to the requested
shape.

\textbf{Graceful relaxation (lines~\ref{alg:relax}--\ref{alg:relax-end}).} When
no strict placement exists, a job that allows relaxation ($\mathit{canRelax} == \mathit{true}$) and has waited for at least
$\mathit{waitThreshold}$ is not left waiting indefinitely. Each iteration raises the $\mathit{stretch}$
budget by a small fraction, which essentially allows $\mathit{step}$ number of
edges to be relaxed and take multi-hop paths. \textsc{PlaceMultiCube} is invoked again under the
looser $\mathit{stretch}$ budget. The first iteration that yields a candidate is ranked and committed
exactly as in the strict case, so the job degrades $\mathit{step}$ edges at a time rather than
jumping to an arbitrarily scattered placement. How far this loosening may go is
under the user's control: $\mathit{maxStretch}$ caps the budget that relaxation can
reach (line~\ref{alg:relax-cap}), so users decide how much communication quality
they are willing to trade for an earlier start. Once the cap is hit, the job is
deferred and waits for capacity to free up instead.

In our experiments, we set the relaxation criteria conservatively so that it is
rarely invoked, and
\SYSNAME still finds feasible placements through the strict search alone.
Relaxation is thus a safety valve for long-waiting jobs rather than a routine
path. The \textsc{Rank} function currently prioritizes minimal reconfiguration and compact
placement, but it is a pluggable function. Other metrics, such as weighting
fragmentation by how long a job holds its cubes, or a different priority among
the current ones, may suit other clusters and workloads, and we leave this
study to future work.

\section{Hardware testbed} \label{sec:rfold-testbed}

\begin{figure}[t]
  \centering
  \includegraphics[width=3.33in]{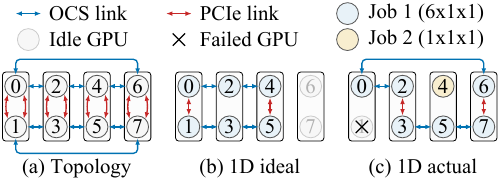}
  \caption{(a) The $4\times2$ testbed topology, (b) ideal Qwen job
  ($6\times1\times1$) placement,
  (c) actual job placement.}
  \label{fig:testbed-cluster}
  \phantomsubcaption\label{fig:testbed-topology}
  \phantomsubcaption\label{fig:testbed-ideal}
  \phantomsubcaption\label{fig:testbed-actual}
\end{figure}

In this section, we evaluate the job placement generated by \SYSNAME on a
small-scale hardware testbed to demonstrate that \SYSNAME can achieve job
performance comparable to the ideal placement.
Our testbed has four servers, each with two NVIDIA L40 GPUs~\cite{nvidia-l40}. All servers are connected to a Polatis
6000 32-port OCS~\cite{polatis-6000}. We reconfigure the OCS connections to
form a $4\times2$ torus. Each GPU is assigned
two 100\,Gb/s Ethernet interfaces on a ConnectX-6 Dx NIC. The GPU-to-GPU interconnect within a server
uses PCIe links of 512\,Gb/s. So the OCS links are the speed bottleneck, but we have confirmed that heterogeneous bandwidth
does not affect the placement comparison
(see Appendix~\ref{app:testbed-extended} for more details). Figure~\ref{fig:testbed-topology} shows
the testbed topology.

We have also developed a custom collective communication backend in MSCCL++~\cite{hwang2026msccl} that can
(1) adaptively map collective communication on logical rings onto physical ring
topologies (regular or
irregular) to support AllReduce, ReduceScatter, AllGather, and Send/Receive
operations, and (2) support heterogeneous interconnect technologies and transport
protocols within the same
logical ring, combining intra-server data transfers using memory semantics and
inter-server transfers using RDMA. This communication backend uses bidirectional rings to fully utilize the 
egress and ingress bandwidth, each carrying half of every
chunk, and is exposed to popular ML frameworks such as TorchTitan~\cite{liang2025torchtitan} as a PyTorch library.

We number physical GPUs 0 through 7, with GPUs $2s$ and $2s+1$ on
server $s$. We use a training
workload based on Qwen3~\cite{qwen3} with six dense layers. We only train part
of the model layers with relatively small batches due to the memory constraints
on our GPUs.

\begin{figure}[t]
  \centering
  \includegraphics[width=3.33in]{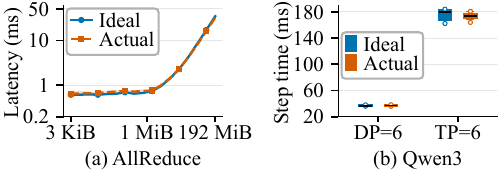}
  \caption{Qwen3 performance. (a) Median AllReduce latency over 20 repetitions
  per tensor size. (b) Boxplot of training-step latency over ten
  repetitions. DP uses
  AllReduce with DP=6. TP uses tensor parallelism with TP=6.}
  \label{fig:testbed-experiment-2}
  \phantomsubcaption\label{fig:testbed-allreduce}
  \phantomsubcaption\label{fig:testbed-step}
\end{figure}

\begin{figure*}[t]
  \centering
  \includegraphics[width=\textwidth,alt={Log-log 2D heatmaps of the joint distribution of job size and duration across five public ML cluster traces.}]{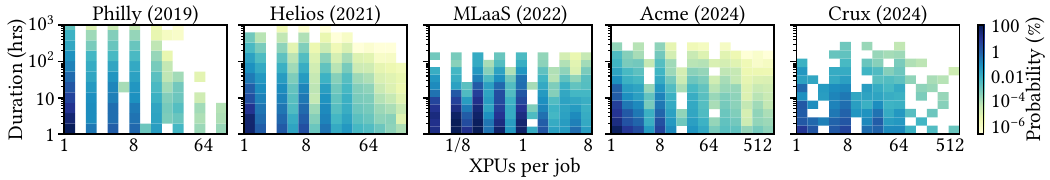}
  \caption{Heatmaps of the joint distribution of job size and duration (log-log) across five public ML cluster traces.}
  \label{fig:heatmap}
\end{figure*}

\begin{figure}[t]
  \centering
  \includegraphics[width=\columnwidth,alt={Timeseries of hourly cluster load.}]{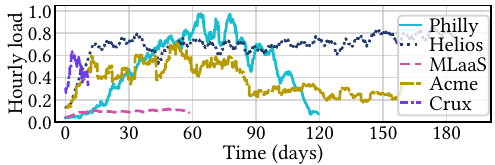}
  \caption{Timeseries of hourly cluster load.}
  \label{fig:load}
\end{figure}

The job to be placed is of shape $6\times1\times1$. \SYSNAME folds the shape onto
GPUs~0--5, with communication following the ring $0\to1\to3\to5\to4\to2\to0$
(Figure~\ref{fig:testbed-ideal}). This placement is referred to as the ideal
placement.
Next, we introduce failures and multi-tenancy into the testbed by marking GPU~1
as failed, and allocating GPU~4 to another job (job 2 in
Figure~\ref{fig:testbed-actual}). As a result, two out of six GPUs in the ideal
placement are no longer usable. To handle this scenario, \SYSNAME generates a
new placement with 1D folding and reconfiguration. Specifically, the two idle
GPUs (GPUs~6 and~7) from the fourth server are reconfigured into this job and a cycle
is formed. The communication is remapped to
$0\to2\to3\to5\to7\to6\to0$, as Figure~\ref{fig:testbed-actual} shows. This placement is referred to as the
actual placement.

Figure~\ref{fig:testbed-allreduce} shows that for all small to large
collective messages in the job, the collective completion time of the ideal
placement and actual placement match closely, which suggests that \SYSNAME can
preserve the communication performance while making placement more flexible.
Figure~\ref{fig:testbed-step} shows that the training iteration times measured under the
ideal and actual placements differ by at most 3.5\%, regardless of
whether this job uses DP or TP.

\section{Evaluation} \label{sec:rfold-eval}

We evaluate \SYSNAME using large-scale simulations with an extended version of
Astra-sim~\cite{astrasim, astrasim2}, a distributed ML job simulator.
We extend Astra-sim with (1) a network backend that models arbitrary,
reconfigurable topologies; (2) multi-tenancy support to model how concurrent
jobs interact under different placements; and (3) a job scheduling layer that
implements \SYSNAME and baseline policies.

All simulations are based on a 16$\times$16$\times$16 3D reconfigurable torus.
OCS reconfiguration time is ignored, since reconfiguration occurs only at the
start of a job and takes negligible time compared to the job's duration. We run
the experiments on 40 CloudLab~\cite{cloudlab} servers, each with dual-socket Intel Xeon Gold 6142 16-core CPUs, 256\,GB of RAM, and a 1\,TB disk.

This section covers how \SYSNAME compares with other placement policies under
different admission policies (\S\ref{sec:rfold-policies}).
\S\ref{sec:rfold-util} quantifies how different placements affect the effective
resource utilization. \S\ref{sec:rfold-failure} and \S\ref{sec:rfold-reconfig}
examine how \SYSNAME holds up under failure and how the level of
reconfigurability (cube size) contributes to overall performance.
Finally, \S\ref{sec:rfold-workloads} discusses other workload patterns.

\subsection{Workload characteristics}
\label{sec:rfold-workload}

Astra-sim takes operation-level dependency graphs of ML jobs as inputs.
This granularity is what lets the simulator correctly model how a
job overlaps computation with communication and how concurrent jobs contend for
network links. However, no public cluster trace records jobs at this
granularity, so we construct our own. As a starting point, we examine public ML
cluster traces~\cite{public_ml_traces, philly, mlaas, helios, acme, crux} collected from GPU clusters built on Clos
networks. In all of them, the job size and duration distributions are highly
skewed: a large fraction of jobs are small and short-lived, as
Figure~\ref{fig:heatmap} shows.

Therefore, we sample job durations directly from these public traces. For job
sizes, we do observe that the distribution shifts with the cluster size over the
years, but since no public trace collected from a TPU cluster can be found, we
rescale the Pareto-like size distribution of the public traces to a 4096-XPU
cluster. A job's shape must be 1D, 2D, or 3D, with each dimension
being either one or even, so a size is legal only if it factors into such a shape. After drawing job
sizes from a Pareto distribution, we draw each job's shape uniformly from the legal shapes of its size.

Figure~\ref{fig:load} plots the hourly load of each public trace over time.
Load levels vary widely from 0.8--1.0 in the busiest clusters
to 0.2--0.6 or lower in others, and the traces share no common arrival
pattern that we could adopt directly. We therefore sweep the load
in each experiment from low to high to cover both congested and underutilized
regimes, and model the job arrival as a Poisson process whose mean
inter-arrival time (IAT) is
\begin{equation}
  \label{eq:iat}
  E[IAT] = \frac{E[S]}{\rho N},
\end{equation}
where $S$ is a job's work in XPU-hours and $N$ is the number of XPUs in the
cluster. The offered load $\rho$ is
\begin{equation}
  \rho = \frac{\sum_{T} S}{NT},
\end{equation}
where $\sum_{T} S$ is the total work arriving during a time window $T$.
Intuitively, $\rho$ is the fraction of XPUs that arriving jobs would keep busy
in an ideal, contention-free cluster.

Finally, we feed the size, shape, duration, and IAT of each job to Astra-sim
STAGE~\cite{stage} to generate per-job Chakra traces~\cite{chakra}, and combine
these traces for multi-tenant simulation in Astra-sim.

\subsection{Admission and placement policies}
\label{sec:rfold-policies}

\begin{figure*}[t]
  \centering
  \includegraphics[width=\textwidth,alt={Four line charts of average job completion time versus offered load for six placement policies, one panel per admission policy: FIFO, SWF, LJSF, and Backfill.}]{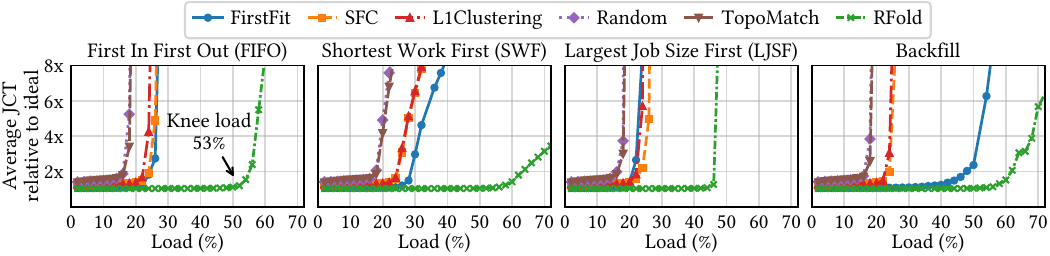}
  \caption{Comparing \SYSNAME with other baseline placement policies under different admission policies.}
  \label{fig:jct-vs-load}
\end{figure*}

To quantify the impact of shape awareness, we run the same trace and sweep the
load $\rho$ from 0.05 to 1.0 using the definition in
\S\ref{sec:rfold-workload}, and report the average JCT of all jobs in the trace at each load under
different placement policies. We also fix the admission policy in each
experiment, so that JCT differences come only from placement and not from the
ordering of jobs.

For example, the leftmost subfigure of Figure~\ref{fig:jct-vs-load} compares
six placement policies under first-in-first-out (FIFO) admission. To put the JCT numbers into perspective, we normalize the average JCT at every load to the ``ideal''
performance. The ideal performance is achieved through placement
over a hypothetical, fully connected mesh of the same 4096 XPUs, in which every XPU is
exactly one hop away from any other XPU, so no two flows ever share a physical link. Hence, a job experiences no
network contention at all and runs at its contention-free JCT.
A curve sitting at 1$\times$
means the policy matches this contention-free performance thus is optimal, while any excess above
1$\times$ is the combined penalty of network contention and queueing delay.

As introduced in \S\ref{sec:rfold-motivation}, the five baseline policies are
the shape-agnostic policies SFC, L1 Clustering, TopoMatch, and Random,
and the shape-aware FirstFit. They all operate on the static
16$\times$16$\times$16 torus. Every curve shows the hockey-stick shape typical of
queueing systems: a long, nearly flat region at low load followed by a sharp,
near-vertical rise. The flat
region sits just above 1$\times$ because at low load a job rarely overlaps with
others, so its only penalty is the modest network contention. The
rise marks the stability knee. As jobs arrive faster than they drain, the queue
builds without bound, and the average JCT shoots up.

The knees sit well below 100\% load, for two distinct reasons that separate
the two families. A shape-agnostic policy makes jobs share many links with other jobs, so they run longer
due to network contention and hold their XPUs longer than expected. This effectively
translates to extra load. Random and TopoMatch
scatter jobs the most and saturate at 16\% offered load, while L1 Clustering and
SFC keep jobs more compact and hold out to 22\% and 24\%. A shape-aware policy loses
capacity for the opposite reason. FirstFit introduces no contention, but its
shape constraint leaves many jobs unplaceable, and under FIFO a single
unplaceable job at the head of the queue blocks every job behind it. This head-of-line (HOL)
blocking idles XPUs and throttles throughput, holding FirstFit to 22\%, even
though its jobs run at near-ideal speed once placed.
\SYSNAME with a 4$\times$4$\times$4 cube size preserves the contention-free shape, so its jobs run at near-ideal
speed, while removing the fragmentation that would otherwise block them. As a
result, \SYSNAME sustains up to 53\% offered load, 2.2--3.3$\times$
higher than the baselines. Even at a steady load of 15\%, \SYSNAME still
outperforms the baselines with 1.3--1.7$\times$ lower average JCT.

FIFO is the
strictest admission policy and, as we saw, leads to HOL blocking. The remaining panels of
Figure~\ref{fig:jct-vs-load} replace it with three policies that relax the
job ordering. Shortest Work First (SWF)~\cite{srpt} serves the job with the
least work (XPUs $\times$ duration) first. Largest Job Size First (LJSF) serves
the job requesting the most XPUs first, following bin-packing heuristics such as
First-Fit Decreasing (FFD)~\cite{ffd, satoshi, epstein}.
Backfill~\cite{backfill} lets later jobs jump ahead to fill idle XPUs as long as
they do not delay the head job.

The admission policy shifts the knees lower or
higher depending on how it orders jobs. SWF and Backfill relieve HOL blocking,
so shape-aware policies like FirstFit can sustain higher load than under
FIFO. LJSF does the opposite. It always puts the largest pending job at the head of the queue and
halts admission until that job fits, creating worse HOL blocking and pulling \SYSNAME's knee down to
46\%. Nevertheless, \SYSNAME sustains the highest load regardless of
the admission policy.

\subsection{Cluster utilization}
\label{sec:rfold-util}

\begin{figure*}[t]
  \centering
  \begin{minipage}[t]{4.6in}
    \centering
    \includegraphics[width=4.6in,alt={Two line charts: time-averaged cluster occupancy and effective utilization versus offered load under FIFO admission.}]{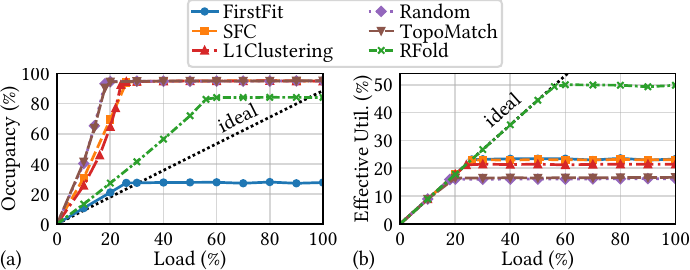}
    \caption{(a) time-averaged cluster occupancy and (b) effective utilization
      versus offered load, for different placement policies under FIFO
      admission.}
    \label{fig:occupancy-vs-load}
    \phantomsubcaption\label{fig:occupancy}
    \phantomsubcaption\label{fig:effective-util}
  \end{minipage}
  \hfill
  \begin{minipage}[t]{2.25in}
    \centering
    \includegraphics[width=2.25in,alt={Line chart of average JCT versus offered load at several reconfiguration cube sizes.}]{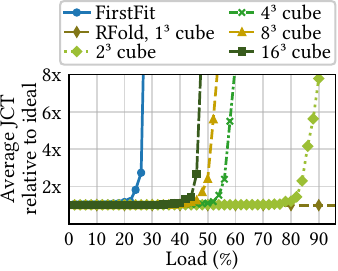}
    \caption{JCT performance of FirstFit and \SYSNAME at different cube
      sizes.}
    \label{fig:jct-vs-cube}
  \end{minipage}
  \stackedfigbreak
  \begin{minipage}[t]{4.4in}
    \centering
    \includegraphics[width=4.4in,alt={Line charts of average JCT versus offered load under node failure, at three failure rates.}]{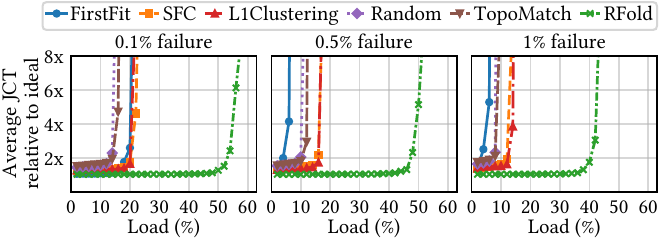}
    \caption{Comparing \SYSNAME and other placement policies when different
      fractions of XPUs have failed.}
    \label{fig:jct-vs-failure}
  \end{minipage}
  \hfill
  \begin{minipage}[t]{2.5in}
    \centering
    \includegraphics[width=2.5in,alt={Bar charts of shape placeability as a function of the reconfiguration cube size.}]{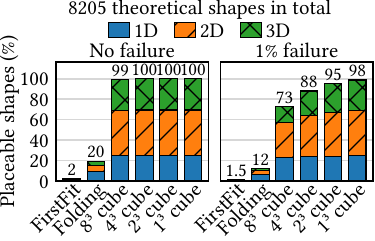}
    \caption{Shape placeability on a 16$^3$ torus, affected by failure and
      reconfigurability.}
    \label{fig:shape-placeability}
  \end{minipage}
\end{figure*}

Besides JCT, which reflects job performance, we also care about resource
utilization, that is, how much of the cluster's XPU capacity does useful work.
The common metric to measure utilization is real-time cluster occupancy, the
fraction of XPUs allocated to running jobs. Figure~\ref{fig:occupancy} shows
the time-averaged occupancy as load increases. The dotted line is the occupancy of the ideal
placement, in which every job runs at its
contention-free speed and there is no shape-induced HOL blocking. Its occupancy increases linearly with the load, as
expected. The occupancy of every placement policy also rises roughly linearly
with the load until it plateaus. The shape-agnostic policies reach almost
100\% occupancy, whereas the shape-aware FirstFit plateaus at roughly 28\% and
\SYSNAME plateaus at 84\%.

The occupancy number is, unfortunately, inflated. An XPU counts as occupied as soon as it
is allocated, regardless of whether its job is computing or stalled on a congested link.
Contention stretches each job, so the job holds its XPUs longer than its
contention-free runtime requires, and the more contention a policy creates, the
higher its occupancy. Indeed, Random and TopoMatch, which scatter jobs the most,
fill the cluster first.

A more accurate metric should be effective utilization, which discounts each job's
occupancy by its slowdown. For example, if contention slows a job by 2$\times$,
each of its XPUs counts as only half busy. Formally,
\begin{equation}
  \label{eq:eff-util}
  \mathrm{Util} =\frac{1}{NT}\sum_{j} \frac{n_j d_j}{s_j}
  = \frac{1}{NT}\sum_{j} n_j d_j^{*},
\end{equation}
where job $j$ holds $n_j$ XPUs for time $d_j$ within the window $T$, and
$s_j = d_j / d_j^{*}$ is its slowdown over its contention-free runtime $d_j^{*}$.
Dropping the $1/s_j$ discount gives occupancy. Effective utilization thus measures the rate of useful work. In steady
state it cannot exceed $\rho$, and it equals $\rho$ while the cluster keeps up
with arrivals.

Figure~\ref{fig:effective-util} shows that this metric removes the inflation.
Every policy follows the ideal line until its knee and then plateaus, and each
plateau matches the maximum load the policy sustains in
\S\ref{sec:rfold-policies}. The
ranking also inverts under effective utilization. Random and TopoMatch, the first to fill the cluster,
plateau lowest at 16.1\% and 16.6\%, respectively, so less than a fifth of their 95\% occupancy is
useful work. FirstFit, the least occupied, plateaus at 23.3\%, level with
SFC (23\%) and above L1 Clustering (21.4\%). \SYSNAME plateaus at 49.8\%,
which is 2--3$\times$ higher than the baselines.

\subsection{Failure resilience}
\label{sec:rfold-failure}

Failures can significantly impact a torus network because XPUs in the torus
connect directly to one another. A failed XPU also cuts the links to all of its
neighbors, and messages that would transit it must be routed around it. Failures
therefore leave holes in the torus topology and make certain shapes unplaceable.
For a shape-aware placement policy, a failed XPU fragments the
contiguous XPUs around it into smaller intact pieces until the failure is fixed,
so no shape larger than
those pieces can be placed in that area.

We quantify this impact by repeating the FIFO load sweep with a random set of
XPUs marked as failed and excluded from placement. We study failure rates of 0.1\%, 0.5\%, and 1\% (quite extreme) and keep
all other parameters unchanged.

Figure~\ref{fig:jct-vs-failure} plots the average JCT against offered load at
each failure rate. At a 0.1\% failure rate, the curves look very similar to the
failure-free FIFO panel of Figure~\ref{fig:jct-vs-load}, and \SYSNAME
significantly outperforms the other policies: Random and TopoMatch reach their
knees at 14\% load, FirstFit at 18\%, and L1 Clustering and SFC at 20\%, while
\SYSNAME holds out to 52\%. As the failure rate
increases, the knee of every policy shifts to the left. In other words, with
more failures, no placement policy can place as many jobs, so each sustains
less load. At a 1\% failure rate, the knees drop to 6\% for FirstFit, 8\% for
Random and TopoMatch, and 12\% for L1 Clustering and SFC. Nevertheless,
\SYSNAME still outperforms the baselines even under heavy failure. At the 1\%
rate, it sustains 38\% load, 3.2$\times$ higher than the best baseline.

\subsection{Reconfigurability}
\label{sec:rfold-reconfig}

\begin{figure}[t]
  \centering
  \includegraphics[width=3.3in,alt={Bar chart of the maximum sustainable load of six placement policies under five workload patterns: uniform, Pareto default, Pareto large, mostly 3D, and single shape.}]{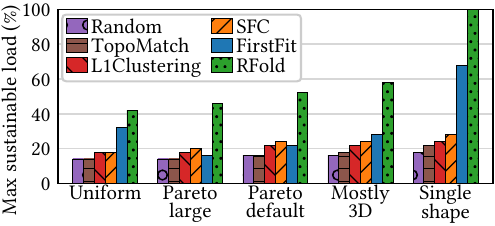}
  \caption{Maximum sustainable load achieved under five different workload
    patterns.}
  \label{fig:max-load}
\end{figure}

Introducing OCSes into the torus opens a new dimension of placement
flexibility, and it is one that none of the fixed-topology policies can use, so
reconfigurability is a lever that benefits \SYSNAME alone. This subsection
therefore studies \SYSNAME in isolation and asks how the level of
reconfigurability, that is, how many OCS ports each cube is given, or the size of a cube, shapes its
performance.

We quantify the level of reconfigurability as the ratio of OCS links to static
links. For a given torus, this ratio is set by the size of the hardwired cube
into which the torus is partitioned. Only the links on a cube's surface pass
through the OCSes, so smaller cubes put more links under OCS control and let
\SYSNAME wire free XPUs together to match a wider range of job shapes. The default 4$\times$4$\times$4 cube
matches the granularity of the Google TPU v4 cluster. At one extreme, a
1$\times$1$\times$1 cube makes every link reconfigurable, and the torus becomes
a fully reconfigurable mesh in which any shape can be realized wherever free
capacity exists. At the other extreme, a 16$\times$16$\times$16 cube spans the whole
torus and leaves nothing to reconfigure, so only folding takes effect in \SYSNAME.

We evaluate \SYSNAME with cube sizes from 1$\times$1$\times$1 all the way to 16$\times$16$\times$16, doubling the cube
edge at each step. Figure~\ref{fig:jct-vs-cube} plots the
resulting average JCT, normalized to the ideal. The knees follow the level
of reconfigurability directly. FirstFit reaches its knee at 22\% load.
\SYSNAME with 16$\times$16$\times$16 cubes, where only folding takes effect,
already reaches 44\%, double FirstFit. Smaller cubes raise the knee to
46\% with 8$\times$8$\times$8, 53\% with 4$\times$4$\times$4, and 80\% with
2$\times$2$\times$2. With 1$\times$1$\times$1 cubes, we essentially reach
ideal performance. However, the OCS port count limits how close we can get to
ideal performance. For example,
1$\times$1$\times$1 cubes are infeasible in practical deployments, but with the
Telescent G5~\cite{telescent-g5}, an OCS with 1,008 ports, we can
build a reconfigurable torus with 2$\times$2$\times$2 cubes.

The load sweeps above cover only a small fraction of the shapes that users may
theoretically request. For a fair comparison with FirstFit, the trace
contains only shapes that FirstFit can place on the static torus. These are
only 2\% of the 8205 theoretical shapes, that is, every A$\times$B$\times$C with
$A \cdot B \cdot C \leq 4096$ where each of $A$, $B$, and $C$ is either 1 or
even, counting rotations of a shape once. Figure~\ref{fig:shape-placeability}
sets load and admission aside and measures what fraction of these shapes each
policy can place as a single job into an empty 16$\times$16$\times$16 torus.

Folding and reconfiguration each let \SYSNAME place more shapes. Folding alone,
without reconfiguration, raises placeability from 2\% to 20\%. Reconfiguration unlocks the 2D and 3D
shapes that a static torus struggles to host. With both combined, \SYSNAME
places 99\% of the shapes with 8$\times$8$\times$8 cubes and 100\% with
4$\times$4$\times$4 cubes or smaller. Failures leave holes in the torus and shrink these numbers. With 1\% of XPUs
failed, FirstFit drops to 1.5\% and folding alone to 12\%. Folding and
reconfiguration together with 4$\times$4$\times$4 cubes still place 88\% of the
shapes.
Smaller cubes contain the damage further, reaching 95\% with
2$\times$2$\times$2 and 98\% with 1$\times$1$\times$1 cubes.

\subsection{More workload patterns}
\label{sec:rfold-workloads}

The evaluation so far uses the Pareto workload of \S\ref{sec:rfold-workload},
which we call Pareto default. Its average job size is 40 XPUs, and about 60\% of
its jobs have 1D shapes. To test whether \SYSNAME's advantage depends on this
mix, we vary the workload while holding FIFO admission and the load sweep fixed.
Workload ``Pareto large'' upscales some of the jobs in the trace, raising the average job
size to 64 XPUs. Workload ``Uniform'' replaces the Pareto distribution and draws job sizes
uniformly between 1 and 4096. Workload ``Mostly 3D'' inverts the shape mix of Pareto
default, so that about 60\% of its jobs have 3D shapes. Workload ``Single shape'' gives every
job the same 4$\times$4$\times$2 shape, which tiles the 16$\times$16$\times$16
torus exactly, so this pattern removes fragmentation from the comparison and
isolates communication efficiency. For each pattern, Figure~\ref{fig:max-load}
reports the maximum sustainable load---the highest offered load at which a
policy's average JCT stays bounded.

\SYSNAME sustains the highest load under every pattern, which is 1.3--2.3$\times$ the best baseline in each
case. The shape-agnostic policies have similar loads across these patterns.
FirstFit is the
most workload-sensitive policy. It sustains 32\% under uniform and 28\% under
mostly 3D, but only 22\% under Pareto default and 16\% under Pareto large, so
both a larger share of 1D shapes and the larger jobs of Pareto large cost it
sustainable load.

The single-shape workload shows what remains once fragmentation is gone.
FirstFit sustains 68\%,
far above its level under the other patterns, yet it still falls short of
\SYSNAME's 100\%. The remaining gap is communication. On the static torus, each
of the job's two four-XPU dimensions covers only part of a 16-XPU ring and forms
an open line (\S\ref{sec:design_reconfig}), so each ring's closing step travels
three hops instead of one and every job runs slower. \SYSNAME closes each ring
through the OCS, so its jobs run at their ideal speed.

\section{Discussion} \label{sec:rfold-discussion}

\textbf{Mixture-of-Experts.} MoE has become a common technique for scaling
models~\cite{shazeer2017moe}. Its expert parallelism (EP) dimension generates
all-to-all traffic: instead of exchanging data with one neighbor,
each XPU sends data to many peers. Mapping this traffic onto a 1D
ring sends most messages across many hops and increases their latency. One
solution is to map the EP dimension onto two or more torus dimensions
instead of a single ring~\cite{ying2018image}, or to use a twisted
torus~\cite{twisted-torus}, which shortens the paths and reduces all-to-all
latency. Another is to build a full-mesh topology for MoE, as TPU~8i does with
Boardfly~\cite{tpu8}. \SYSNAME
already supports multi-dimensional tori and can be extended to support other
topologies. We leave this to future work.

\textbf{New admission policy and finer-grained reconfiguration.} While
admission policy is not the focus of this work, we believe that a new
placement-aware admission policy, designed to complement \SYSNAME, could
further improve JCT and utilization. For example, such a policy could leverage \SYSNAME to test the
placeability of jobs in the queue and adjust the scheduling order accordingly.
In addition, \SYSNAME currently
reconfigures the OCS only once, when a job starts. Reconfiguring during a job's
lifetime could further improve failure resilience and job performance. We leave
both directions to future work.

\section{Related work} \label{sec:rfold-relwork}

\textbf{Topology reconfiguration.} TPU clusters~\cite{tpuv4, resiliency_at_scale}
deploy OCSes between 4$\times$4$\times$4 cubes to build a more flexible torus,
and rewire around failed cubes to increase availability. \SYSNAME builds on this
topology to improve job placement and resource utilization. TopoOpt~\cite{topoopt} co-optimizes the
topology and parallelization strategy of a training job, rewiring once per job. Opus~\cite{opus} replaces the electrical switches of a
rail-optimized scale-out fabric with OCSes that it reconfigures within a job at
each parallelism phase boundary, and ACTINA~\cite{actina} quantifies when such
in-job reconfiguration outperforms reconfiguring once per job and proposes an
OCS-based multi-dimensional all-to-all topology. All three target individual
jobs, while \SYSNAME targets multi-tenant clusters.
GRAP~\cite{grap} gives each large job exclusive groups of a reconfigurable
Dragonfly and rewires the links between those groups to match the job's
traffic. Unlike \SYSNAME, GRAP has no notion of job shape and does not
take advantage of ML communication patterns. Bandwidth steering~\cite{bwsteering} allocates
bandwidth at a finer granularity instead of making or breaking whole links. This is a more
powerful hardware substrate that \SYSNAME could leverage. MorphLux~\cite{morphlux}
introduces reconfigurability into a similar multi-tenant torus setting, but it mainly
targets rack-level use, whereas \SYSNAME addresses placement across the whole cluster.

\textbf{Direct-connect topologies.} ML collectives heavily rely on
neighbor-to-neighbor data exchanges.
Direct-connect topologies such as mesh/torus~\cite{tpuv2, tpuv4, neuron, trainium1, trainium2, wse3, blackhole, dojo, bow}
and Dragonfly~\cite{dragonfly, switch-less-dragonfly, ubmesh}
are therefore a natural fit,
and many real systems adopt them.
However, direct-connect topologies depart from uniform-bandwidth Clos networks,
which signifies the importance of job placement. \SYSNAME is designed to fill this gap.

\textbf{Job scheduling.} A large body of schedulers improves job performance
in multi-tenant clusters by deciding when to start each job and how many
accelerators to grant it. Policies range from first-come-first-served queues
to backfill~\cite{backfill} and shortest-job-first ordering~\cite{srpt}.
Optimus~\cite{optimus} and Gandiva~\cite{gandiva}
elastically resize jobs to improve JCT, and Tiresias~\cite{tiresias} and
Themis~\cite{themis} both preempt jobs, to reduce JCT and to improve fairness,
respectively.
Synergy~\cite{synergy}, Gavel~\cite{gavel}, Sia~\cite{sia},
Lyra~\cite{lyra}, and Muri~\cite{muri} schedule heterogeneous
resources but do not consider the interconnect topology.
General-purpose cluster managers such as Borg~\cite{borg, borg-ng},
TetriSched~\cite{tetrisched}, YARN~\cite{yarn}, Mesos~\cite{mesos},
Kubernetes~\cite{k8s}, Sparrow~\cite{sparrow}, and SLURM~\cite{slurm} pack
several resource types but assume the big-switch
abstraction of a Clos network, under which scheduling decisions are
placement-oblivious. These policies are orthogonal to \SYSNAME, and we
show in \S\ref{sec:rfold-policies} that \SYSNAME works with different admission
policies. Cassini~\cite{cassini} and Crux~\cite{crux} both manage network contention
among jobs that already share links in a fixed network, whereas \SYSNAME reduces
link sharing through folding and reconfiguration.

\textbf{High-performance computing (HPC) and ML.} HPC and ML workloads share
similarities in problem decomposition; both distribute computation across
parallel nodes and iterate over discrete time steps. While both rely on
neighbor-based point-to-point data exchanges and synchronization
collectives~\cite{anthony-hoti, klenk-isc, li-apnet, rico-survey, suresh-cluster},
their communication patterns differ in two key respects. First, ML
workloads~\cite{anthony-hoti, li-apnet} typically exhibit deterministic
communication volume and schedules (except for MoE models~\cite{gshard}). Conversely, many HPC
workloads~\cite{amr, ChaNGa, community-detect, overset-grid} dynamically change
message sizes and sender/receiver pairs based on intermediate
results. Second, while ML parallelization strategies always yield cuboid shapes,
HPC workload shapes are often unstructured~\cite{sph, alya, rbf}.

Job placement in HPC clusters has been extensively studied. Many proposals
focus on mapping single jobs to tori using graph
embedding~\cite{aleliunas-toc82, fan-toc24, yu-sc06, yu-candar} or simple
heuristics~\cite{bhatele-hipc14, bhatele-ipdps08, deveci-tpds19}. Other
works~\cite{galvez-ics17, georgiou-icdcn17, hoefler-ics11, tuncer-ics15, zimmer-sc16}
explore job mapping in arbitrary network topologies. These approaches primarily
aim to reduce the average hop count that a message traverses. There are also
prior studies on improving resource utilization in
multi-tenant systems through packing and
defragmentation~\cite{lpms, li-ispdc17, backfill, tang-ipdps11}. However,
existing solutions do not directly address the problem
considered in this paper for two reasons. First, they are
often tailored to specific scientific applications and do not adapt well to ML. Second, topology reconfiguration introduces a new
dimension to job placement that remains unexplored.

\section{Conclusion} \label{sec:rfold-conclusion}

Placing ML jobs on a multi-tenant torus cluster forces a trade-off
between contention and fragmentation: honoring a job's shape strands idle XPUs,
while scattering the job slows its collectives. We propose \SYSNAME, which
escapes this trade-off by folding the shape of each job into equivalent shapes that
are easier to place and changing the cluster topology by reconfiguring an OCS layer to join cubes into the torus
each shape needs. Our evaluation results show that \SYSNAME delivers
the lowest average JCT at nearly every load, sustains 1.2--3.3$\times$ higher
load than any baseline before saturation, and improves the
effective resource utilization from around 20\% to 50\%.

\emph{This work does not raise any ethical concerns.}

\newcommand{\balanceatref}{105}
\makeatletter
\pretocmd{\@bibitem}{\ifnum\value{enumiv}=\numexpr\balanceatref-1\relax\balance\fi}{}{}
\makeatother
\bibliographystyle{plain}
\bibliography{bibs/ml, bibs/sched, bibs/trace, bibs/xpu, bibs/hpc, bibs/general}

@inproceedings{dor,
author = {Montanana, Jose Miguel and Koibuchi, Michihiro and Matsutani, Hiroki and Amano, Hideharu},
title = {Balanced Dimension-Order Routing for k-ary n-cubes},
year = {2009},
isbn = {9780769538037},
publisher = {IEEE Computer Society},
address = {USA},
url = {https://doi.org/10.1109/ICPPW.2009.64},
doi = {10.1109/ICPPW.2009.64},
booktitle = {Proceedings of the 2009 International Conference on Parallel Processing Workshops},
pages = {499–506},
numpages = {8},
series = {ICPPW '09}
}

@INPROCEEDINGS{dragonfly,
  author={Kim, John and Dally, Wiliam J. and Scott, Steve and Abts, Dennis},
  booktitle={2008 International Symposium on Computer Architecture}, 
  title={Technology-Driven, Highly-Scalable Dragonfly Topology}, 
  year={2008},
  volume={},
  number={},
  pages={77-88},
  doi={10.1109/ISCA.2008.19}}

@ARTICLE{twisted-torus,
  author={Camara, Jose M. and Moreto, Miquel and Vallejo, Enrique and Beivide, Ramon and Miguel-Alonso, Jose and Martinez, Carmen and Navaridas, Javier},
  journal={IEEE Transactions on Parallel and Distributed Systems},
  title={Twisted Torus Topologies for Enhanced Interconnection Networks},
  year={2010},
  volume={21},
  number={12},
  pages={1765--1778},
  doi={10.1109/TPDS.2010.30}}

@article{apollo,
  title = {Mission {Apollo}: Landing Optical Circuit Switching at Datacenter Scale},
  author = {Urata, Ryohei and Liu, Hong and Yasumura, Kevin and Mao, Erji and Berger, Jill and Zhou, Xiang and Lam, Cedric and Bannon, Roy and Hutchinson, Darren and Nelson, Daniel and Poutievski, Leon and Singh, Arjun and Ong, Joon and Vahdat, Amin},
  journal = {arXiv preprint arXiv:2208.10041},
  year = {2022},
  eprint = {2208.10041},
  archivePrefix = {arXiv},
  primaryClass = {cs.NI}
}

@inproceedings{pipswitch,
author = {Eric Ding and Rachee Singh},
booktitle = {Optical Fiber Communication Conference (OFC) 2025},
journal = {Optical Fiber Communication Conference (OFC) 2025},
pages = {W2A.41},
publisher = {Optica Publishing Group},
title = {PipSwitch: A Circuit Switch Using Programmable Integrated Photonics},
year = {2025},
url = {https://opg.optica.org/abstract.cfm?URI=OFC-2025-W2A.41},
doi = {10.1364/OFC.2025.W2A.41},
}

@inproceedings{opus,
author = {Ding, Eric and Lyu, Barry and Kataria, Bhaskar and Singh, Rachee},
title = {{Opus}: Photonic Rail-Optimized Fabric in {ML} Datacenters},
booktitle = {Proceedings of the ACM SIGCOMM 2026 Conference},
series = {SIGCOMM '26},
year = {2026},
pages = {922--939},
publisher = {Association for Computing Machinery},
address = {New York, NY, USA},
doi = {10.1145/3789240.3829187},
url = {https://doi.org/10.1145/3789240.3829187},
}

@inproceedings{actina,
author = {Wu, Zhenguo and Klenk, Benjamin and Dennison, Larry and Bergman, Keren},
title = {{ACTINA}: Adapting Circuit-Switching Techniques for {AI} Networking Architectures},
booktitle = {Proceedings of the International Conference for High Performance Computing, Networking, Storage and Analysis (SC)},
series = {SC '25},
year = {2025},
pages = {1211--1222},
publisher = {Association for Computing Machinery},
address = {New York, NY, USA},
doi = {10.1145/3712285.3759842},
url = {https://doi.org/10.1145/3712285.3759842},
}

@inproceedings{bwsteering,
  author = {Michelogiannakis, George and Shen, Yiwen and Teh, Min Yee and Meng, Xiang and Aivazi, Benjamin and Groves, Taylor and Shalf, John and Glick, Madeleine and Ghobadi, Manya and Dennison, Larry and Bergman, Keren},
  title = {Bandwidth steering in {HPC} using silicon nanophotonics},
  booktitle = {Proceedings of the International Conference for High Performance Computing, Networking, Storage and Analysis (SC)},
  year = {2019},
  doi = {10.1145/3295500.3356145},
}

@inproceedings{astrasim,
author = {Rashidi, Saeed and Sridharan, Srinivas and Srinivasan, Sudarshan and Krishna, Tushar},
title = {{ASTRA-SIM}: Enabling {SW/HW} Co-Design Exploration for Distributed {DL} Training Platforms},
booktitle = {2020 IEEE International Symposium on Performance Analysis of Systems and Software (ISPASS)},
year = {2020}
}

@inproceedings{astrasim2,
author = {Won, William and Heo, Taekyung and Rashidi, Saeed and Sridharan, Srinivas and Srinivasan, Sudarshan and Krishna, Tushar},
title = {{ASTRA-sim2.0}: Modeling Hierarchical Networks and Disaggregated Systems for Large-model Training at Scale},
booktitle = {2023 IEEE International Symposium on Performance Analysis of Systems and Software (ISPASS)},
year = {2023}
}

@inproceedings{cloudlab,
  author = {Duplyakin, Dmitry and Ricci, Robert and Maricq, Aleksander and Wong, Gary and Duerig, Jonathon and Eide, Eric and Stoller, Leigh and Hibler, Mike and Johnson, David and Webb, Kirk and Akella, Aditya and Wang, Kuangching and Ricart, Glenn and Landweber, Larry and Elliott, Chip and Zink, Michael and Cecchet, Emmanuel and Kar, Snigdha and Mishra, Prabodh},
  title = {The Design and Operation of {CloudLab}},
  booktitle = {2019 USENIX Annual Technical Conference (USENIX ATC 19)},
  pages = {1--14},
  year = {2019},
}

@inproceedings{stage,
  author = {Man, Changhai and Park, Joongun and Wu, Hanjiang and Xu, Huan and Sridharan, Srinivas and Krishna, Tushar},
  title = {Scalable Synthesis of Distributed {LLM} Workloads through Symbolic Tensor Graphs},
  booktitle = {2026 ACM/IEEE 53rd Annual International Symposium on Computer Architecture (ISCA)},
  pages = {2425--2441},
  year = {2026},
  doi = {10.1109/ISCA66397.2026.00170},
}

@inproceedings{chakra,
  author = {Sridharan, Srinivas and Badea, Theodor-Adrian and Balogh, Andy and Beckmann, Bradford M. and Coutinho, Brian and Feng, Louis and Fu, Sheng and Gao, Sanshan and Garakani, Mehryar and Heo, Taekyung and Kanter, David and Ladd, Josh and Li, Ziwei and Liu, Winston and Man, Changhai and Mihailescu, Dan and More, Spandan and Park, Joongun and Ramachandran, Ashwin and Ramakrishnaiah, Vinay and Rashidi, Saeed and Reddi, Vijay Janapa and Sharma, Puneet and Tian, Phio and Won, William and Wu, Hanjiang and Xu, Huan and Yoo, Jinsun and Krishna, Tushar},
  title = {{MLCommons Chakra}: Advancing Performance Benchmarking and Co-design using Standardized Execution Traces},
  booktitle = {Proceedings of the 9th Conference on Machine Learning and Systems (MLSys)},
  year = {2026},
}

@misc{telescent-g5,
    author = {{Telescent}},
    year  = {2024},
    title = {{G5 Network Topology Manager (NTM)}},
    howpublished = {\url{https://www.telescent.com/products}},
}

@inproceedings{meta-roce,
author = {Gangidi, Adithya and Miao, Rui and Zheng, Shengbao and Bondu, Sai Jayesh and Goes, Guilherme and Morsy, Hany and Puri, Rohit and Riftadi, Mohammad and Shetty, Ashmitha Jeevaraj and Yang, Jingyi and Zhang, Shuqiang and Fernandez, Mikel Jimenez and Gandham, Shashidhar and Zeng, Hongyi},
title = {{RDMA} over {Ethernet} for Distributed Training at {Meta} Scale},
booktitle = {Proceedings of the ACM SIGCOMM 2024 Conference},
series = {SIGCOMM '24},
year = {2024},
pages = {57--70},
publisher = {Association for Computing Machinery},
address = {New York, NY, USA},
doi = {10.1145/3651890.3672233},
url = {https://doi.org/10.1145/3651890.3672233},
}

@inproceedings{alibaba-hpn,
author = {Qian, Kun and Xi, Yongqing and Cao, Jiamin and Gao, Jiaqi and Xu, Yichi and Guan, Yu and Fu, Binzhang and Shi, Xuemei and Zhu, Fangbo and Miao, Rui and Wang, Chao and Wang, Peng and Zhang, Pengcheng and Zeng, Xianlong and Ruan, Eddie and Yao, Zhiping and Zhai, Ennan and Cai, Dennis},
title = {{Alibaba HPN}: A Data Center Network for Large Language Model Training},
booktitle = {Proceedings of the ACM SIGCOMM 2024 Conference},
series = {SIGCOMM '24},
year = {2024},
pages = {691--706},
publisher = {Association for Computing Machinery},
address = {New York, NY, USA},
doi = {10.1145/3651890.3672265},
url = {https://doi.org/10.1145/3651890.3672265},
}

@book{leBoudecThiranNetworkCalculus,
  author    = {Jean-Yves {Le Boudec} and Patrick Thiran},
  title     = {Network Calculus: A Theory of Deterministic Queuing Systems for the Internet},
  publisher = {Springer},
  series    = {Lecture Notes in Computer Science},
  volume    = {2050},
  year      = {2001},
  url       = {https://leboudec.github.io/netcal/latex/netCalBook.pdf},
  note      = {Online version dated August 23, 2022; see Sections 1.4 and 2.1.2}
}

@inproceedings{li-apnet,
author = {Li, Wenxue and Liu, Xiangzhou and Li, Yuxuan and Jin, Yilun and Tian, Han and Zhong, Zhizhen and Liu, Guyue and Zhang, Ying and Chen, Kai},
title = {Understanding Communication Characteristics of Distributed Training},
year = {2024},
isbn = {9798400717581},
publisher = {Association for Computing Machinery},
address = {New York, NY, USA},
url = {https://doi.org/10.1145/3663408.3663409},
doi = {10.1145/3663408.3663409},
booktitle = {Proceedings of the 8th Asia-Pacific Workshop on Networking},
pages = {1–8},
numpages = {8},
location = {Sydney, Australia},
series = {APNet '24}
}

@INPROCEEDINGS{anthony-hoti,
  author={Anthony, Quentin and Michalowicz, Benjamin and Hatef, Jacob and Xu, Lang and Abduljabbai, Mustafa and Shafi, Aamir and Subramoni, Hari and Panda, Dhabaleswar K.},
  booktitle={2024 IEEE Symposium on High-Performance Interconnects (HOTI)}, 
  title={Demystifying the Communication Characteristics for Distributed Transformer Models}, 
  year={2024},
  volume={},
  number={},
  pages={57-65},
  doi={10.1109/HOTI63208.2024.00020}}

@INPROCEEDINGS{suresh-cluster,
  author={Suresh, Kaushik Kandadi and Ramesh, Bharath and Kuncham, Goutham Kalikrishna Reddy and Subramoni, Hari and Panda, Dhabaleswar K. DK},
  booktitle={2025 IEEE International Conference on Cluster Computing (CLUSTER)}, 
  title={Towards Dynamic Message Passing Protocols for Stencil-Based Communication Patterns}, 
  year={2025},
  volume={},
  number={},
  pages={1-12},
  doi={10.1109/CLUSTER59342.2025.11186470}}

@article{rico-survey,
author = {Rico-Gallego, Juan A. and D\'{\i}az-Mart\'{\i}n, Juan C. and Manumachu, Ravi Reddy and Lastovetsky, Alexey L.},
title = {A Survey of Communication Performance Models for High-Performance Computing},
year = {2019},
issue_date = {November 2019},
publisher = {Association for Computing Machinery},
address = {New York, NY, USA},
volume = {51},
number = {6},
issn = {0360-0300},
url = {https://doi.org/10.1145/3284358},
doi = {10.1145/3284358},
journal = {ACM Comput. Surv.},
month = jan,
articleno = {126},
numpages = {36}
}

@inproceedings{klenk-isc,
author = {Klenk, Benjamin and Fr\"{o}ning, Holger},
title = {An Overview of MPI Characteristics of Exascale Proxy Applications},
year = {2017},
isbn = {978-3-319-58666-3},
publisher = {Springer-Verlag},
address = {Berlin, Heidelberg},
url = {https://doi.org/10.1007/978-3-319-58667-0_12},
doi = {10.1007/978-3-319-58667-0_12},
booktitle = {High Performance Computing: 32nd International Conference, ISC High Performance 2017, Frankfurt, Germany, June 18–22, 2017, Proceedings},
pages = {217–236},
numpages = {20},
location = {Frankfurt, Germany}
}

@INPROCEEDINGS{amr,
  author={Jain, Ankush and Cranor, Charles D. and Zheng, Qing and Manno, Dominic and Amvrosiadis, George and Grider, Gary A.},
  booktitle={2025 IEEE International Conference on Cluster Computing (CLUSTER)}, 
  title={Lessons from Profiling and Optimizing Placement in AMR Codes}, 
  year={2025},
  volume={},
  number={},
  pages={1-14},
  doi={10.1109/CLUSTER59342.2025.11186462}}

@inproceedings{overset-grid,
author = {Zhao, Ran and Li, Chao and Guo, Xiaowei and Liu, Yi and Long, Sifan and Zhang, Sen and Qiu, Yanlong and Yang, Canqun},
title = {An Improved Parallel Overset Grid Method for Fluid Simulation with Moving Boundary},
year = {2023},
isbn = {9798400708435},
publisher = {Association for Computing Machinery},
address = {New York, NY, USA},
url = {https://doi.org/10.1145/3605573.3605634},
doi = {10.1145/3605573.3605634},
booktitle = {Proceedings of the 52nd International Conference on Parallel Processing},
pages = {818–827},
numpages = {10},
location = {Salt Lake City, UT, USA},
series = {ICPP '23}
}

@INPROCEEDINGS{ChaNGa,
  author={Jetley, Pritish and Gioachin, Filippo and Mendes, Celso and Kale, Laxmikant V. and Quinn, Thomas},
  booktitle={2008 IEEE International Symposium on Parallel and Distributed Processing}, 
  title={Massively parallel cosmological simulations with ChaNGa}, 
  year={2008},
  volume={},
  number={},
  pages={1-12},
  doi={10.1109/IPDPS.2008.4536319}}

@INPROCEEDINGS{community-detect,
  author={Sahu, Subhajit and Kothapalli, Kishore and Banerjee, Dip Sankar},
  booktitle={2024 IEEE International Parallel and Distributed Processing Symposium Workshops (IPDPSW)}, 
  title={Shared-Memory Parallel Dynamic Louvain Algorithm for Community Detection}, 
  year={2024},
  volume={},
  number={},
  pages={1204-1205},
  doi={10.1109/IPDPSW63119.2024.00207}}

@article{sph,
author = {Ihmsen, Markus and Akinci, Nadir and Becker, Markus and Teschner, Matthias},
title = {A Parallel SPH Implementation on Multi-Core CPUs},
journal = {Computer Graphics Forum},
volume = {30},
number = {1},
pages = {99-112},
doi = {https://doi.org/10.1111/j.1467-8659.2010.01832.x},
url = {https://onlinelibrary.wiley.com/doi/abs/10.1111/j.1467-8659.2010.01832.x},
eprint = {https://onlinelibrary.wiley.com/doi/pdf/10.1111/j.1467-8659.2010.01832.x},
year = {2011}
}

@article{rbf,
title = {PetRBF — A parallel O(N) algorithm for radial basis function interpolation with Gaussians},
journal = {Computer Methods in Applied Mechanics and Engineering},
volume = {199},
number = {25},
pages = {1793-1804},
year = {2010},
issn = {0045-7825},
doi = {https://doi.org/10.1016/j.cma.2010.02.008},
url = {https://www.sciencedirect.com/science/article/pii/S0045782510000666},
author = {Rio Yokota and L.A. Barba and Matthew G. Knepley},
}

@article{alya,
author = {Owen, Herbert and Lehmkuhl, Oriol and D’Ambra, Pasqua and Durastante, Fabio and Filippone, Salvatore},
title = {Alya toward exascale: algorithmic scalability using PSCToolkit},
year = {2024},
issue_date = {Jul 2024},
publisher = {Kluwer Academic Publishers},
address = {USA},
volume = {80},
number = {10},
issn = {0920-8542},
url = {https://doi.org/10.1007/s11227-024-05989-y},
doi = {10.1007/s11227-024-05989-y},
journal = {J. Supercomput.},
month = mar,
pages = {13533–13556},
numpages = {24}
}

@ARTICLE{aleliunas-toc82,
  author={Romas Aleliunas and Arnold L. Rosenberg},
  journal={IEEE Transactions on Computers}, 
  title={On Embedding Rectangular Grids in Square Grids}, 
  year={1982},
  volume={C-31},
  number={9},
  pages={907-913},
  doi={10.1109/TC.1982.1676109}}

@INPROCEEDINGS{yu-candar,
  author={Yu, Jiahua and Gu, Qian-Ping},
  booktitle={2015 Third International Symposium on Computing and Networking (CANDAR)}, 
  title={A Practical Algorithm for Embedding Graphs on Torus}, 
  year={2015},
  volume={},
  number={},
  pages={50-57},
  doi={10.1109/CANDAR.2015.10}}

@ARTICLE{fan-toc24,
  author={Fan, Weibei and Xiao, Fu and Lv, Mengjie and Han, Lei and Yu, Shui},
  journal={IEEE Transactions on Computers}, 
  title={Efficient Fault-Tolerant Path Embedding for 3D Torus Network Using Locally Faulty Blocks}, 
  year={2024},
  volume={73},
  number={9},
  pages={2305-2319},
  doi={10.1109/TC.2024.3416695}}

@INPROCEEDINGS{yu-sc06,
  author={Yu, Hao and Chung, I-hsin and Moreira, Jose},
  booktitle={SC '06: Proceedings of the 2006 ACM/IEEE Conference on Supercomputing}, 
  title={Topology Mapping for Blue Gene/L Supercomputer}, 
  year={2006},
  volume={},
  number={},
  pages={52-52},
  doi={10.1109/SC.2006.63}}

@INPROCEEDINGS{bhatele-ipdps08,
  author={Bhatele, Abhinav and Kale, Laxmikant V.},
  booktitle={2008 IEEE International Symposium on Parallel and Distributed Processing}, 
  title={Application-specific topology-aware mapping for three dimensional topologies}, 
  year={2008},
  volume={},
  number={},
  pages={1-8},
  doi={10.1109/IPDPS.2008.4536348}}

@INPROCEEDINGS{bhatele-hipc14,
  author={Bhatele, Abhinav and Jain, Nikhil and Isaacs, Katherine E. and Buch, Ronak and Gamblin, Todd and Langer, Steven H. and Kale, Laxmikant V.},
  booktitle={2014 21st International Conference on High Performance Computing (HiPC)}, 
  title={Optimizing the performance of parallel applications on a 5D torus via task mapping}, 
  year={2014},
  volume={},
  number={},
  pages={1-10},
  doi={10.1109/HiPC.2014.7116706}}

@ARTICLE{deveci-tpds19,
  author={Deveci, Mehmet and Devine, Karen D. and Pedretti, Kevin and Taylor, Mark A. and Rajamanickam, Sivasankaran and Çatalyürek, Ümit V.},
  journal={IEEE Transactions on Parallel and Distributed Systems}, 
  title={Geometric Mapping of Tasks to Processors on Parallel Computers with Mesh or Torus Networks}, 
  year={2019},
  volume={30},
  number={9},
  pages={2018-2032},
  doi={10.1109/TPDS.2019.2900043}}

@inproceedings{hoefler-ics11,
author = {Hoefler, Torsten and Snir, Marc},
title = {Generic topology mapping strategies for large-scale parallel architectures},
year = {2011},
isbn = {9781450301022},
publisher = {Association for Computing Machinery},
address = {New York, NY, USA},
url = {https://doi.org/10.1145/1995896.1995909},
doi = {10.1145/1995896.1995909},
booktitle = {Proceedings of the International Conference on Supercomputing},
pages = {75–84},
numpages = {10},
location = {Tucson, Arizona, USA},
series = {ICS '11}
}

@inproceedings{tuncer-ics15,
author = {Tuncer, Ozan and Leung, Vitus J. and Coskun, Ayse K.},
title = {PaCMap: Topology Mapping of Unstructured Communication Patterns onto Non-contiguous Allocations},
year = {2015},
isbn = {9781450335591},
publisher = {Association for Computing Machinery},
address = {New York, NY, USA},
url = {https://doi.org/10.1145/2751205.2751225},
doi = {10.1145/2751205.2751225},
booktitle = {Proceedings of the 29th ACM on International Conference on Supercomputing},
pages = {37–46},
numpages = {10},
location = {Newport Beach, California, USA},
series = {ICS '15}
}

@INPROCEEDINGS{zimmer-sc16,
  author={Zimmer, Christopher and Gupta, Saurabh and Atchley, Scott and Vazhkudai, Sudharshan S. and Albing, Carl},
  booktitle={SC '16: Proceedings of the International Conference for High Performance Computing, Networking, Storage and Analysis}, 
  title={A Multi-faceted Approach to Job Placement for Improved Performance on Extreme-Scale Systems}, 
  year={2016},
  volume={},
  number={},
  pages={1015-1025},
  doi={10.1109/SC.2016.86}}

@inproceedings{galvez-ics17,
author = {Galvez, Juan J. and Jain, Nikhil and Kale, Laxmikant V.},
title = {Automatic topology mapping of diverse large-scale parallel applications},
year = {2017},
isbn = {9781450350204},
publisher = {Association for Computing Machinery},
address = {New York, NY, USA},
url = {https://doi.org/10.1145/3079079.3079104},
doi = {10.1145/3079079.3079104},
booktitle = {Proceedings of the International Conference on Supercomputing},
articleno = {17},
numpages = {10},
location = {Chicago, Illinois},
series = {ICS '17}
}

@inproceedings{georgiou-icdcn17,
author = {Georgiou, Yiannis and Jeannot, Emmanuel and Mercier, Guillaume and Villiermet, Ad\`{e}le},
title = {Topology-aware resource management for HPC applications},
year = {2017},
isbn = {9781450348393},
publisher = {Association for Computing Machinery},
address = {New York, NY, USA},
url = {https://doi.org/10.1145/3007748.3007768},
doi = {10.1145/3007748.3007768},
booktitle = {Proceedings of the 18th International Conference on Distributed Computing and Networking},
articleno = {17},
numpages = {10},
location = {Hyderabad, India},
series = {ICDCN '17}
}

@INPROCEEDINGS{tang-ipdps11,
  author={Tang, Wei and Lan, Zhiling and Desai, Narayan and Buettner, Daniel and Yu, Yongen},
  booktitle={2011 IEEE International Symposium on Parallel and Distributed Processing}, 
  title={Reducing Fragmentation on Torus-Connected Supercomputers}, 
  year={2011},
  volume={},
  number={},
  pages={828-839},
  doi={10.1109/IPDPS.2011.82}}

@inproceedings{lpms,
author = {Baicheng, Yan and Zhang, Yang and Limin, Xiao and Yi, Zhou and Bing, Wei and Yao, Song},
title = {LPMS: A Low-cost Topology-aware Process Mapping Method for Large-scale Parallel Applications on Shared HPC Systems},
year = {2019},
isbn = {9781450371964},
publisher = {Association for Computing Machinery},
address = {New York, NY, USA},
url = {https://doi.org/10.1145/3339186.3339208},
doi = {10.1145/3339186.3339208},
booktitle = {Workshop Proceedings of the 48th International Conference on Parallel Processing},
articleno = {27},
numpages = {10},
location = {Kyoto, Japan},
series = {ICPP Workshops '19}
}

@ARTICLE{backfill,
  author={Mu'alem, A.W. and Feitelson, D.G.},
  journal={IEEE Transactions on Parallel and Distributed Systems}, 
  title={Utilization, predictability, workloads, and user runtime estimates in scheduling the IBM SP2 with backfilling}, 
  year={2001},
  volume={12},
  number={6},
  pages={529-543},
  doi={10.1109/71.932708}
}

@INPROCEEDINGS{li-ispdc17,
  author={Li, Kangkang and Malawski, Maciej and Nabrzyski, Jarek},
  booktitle={2017 16th International Symposium on Parallel and Distributed Computing (ISPDC)}, 
  title={Reducing Fragmentation on 3D Torus-Based HPC Systems Using Packing-Based Job Scheduling and Job Placement Reconfiguration}, 
  year={2017},
  volume={},
  number={},
  pages={34-43},
  doi={10.1109/ISPDC.2017.11}}

@inproceedings{grap,
  author = {Feng, Guangnan and Dong, Dezun and Zhao, Shizhen and Lu, Yutong},
  title = {{GRAP}: Group-level Resource Allocation Policy for Reconfigurable Dragonfly Network in {HPC}},
  booktitle = {Proceedings of the 37th ACM International Conference on Supercomputing (ICS)},
  year = {2023},
  doi = {10.1145/3577193.3593732},
}

@article{topomatch,
author = {Jeannot, Emmanuel},
title = {Process mapping on any topology with {TopoMatch}},
journal = {Journal of Parallel and Distributed Computing},
volume = {170},
pages = {39--52},
year = {2022},
issn = {0743-7315},
doi = {10.1016/j.jpdc.2022.08.002},
url = {https://doi.org/10.1016/j.jpdc.2022.08.002}
}

@inproceedings{gshard,
  author       = {Dmitry Lepikhin and
                  HyoukJoong Lee and
                  Yuanzhong Xu and
                  Dehao Chen and
                  Orhan Firat and
                  Yanping Huang and
                  Maxim Krikun and
                  Noam Shazeer and
                  Zhifeng Chen},
  title        = {GShard: Scaling Giant Models with Conditional Computation and Automatic
                  Sharding},
  booktitle    = {9th International Conference on Learning Representations, {ICLR} 2021,
                  Virtual Event, Austria, May 3-7, 2021},
  publisher    = {OpenReview.net},
  year         = {2021},
  url          = {https://openreview.net/forum?id=qrwe7XHTmYb},
  bibsource    = {dblp computer science bibliography, https://dblp.org}
}

@inproceedings{shazeer2017moe,
  author       = {Noam Shazeer and
                  Azalia Mirhoseini and
                  Krzysztof Maziarz and
                  Andy Davis and
                  Quoc V. Le and
                  Geoffrey E. Hinton and
                  Jeff Dean},
  title        = {Outrageously Large Neural Networks: The Sparsely-Gated
                  Mixture-of-Experts Layer},
  booktitle    = {5th International Conference on Learning Representations, {ICLR} 2017,
                  Toulon, France, April 24-26, 2017},
  publisher    = {OpenReview.net},
  year         = {2017},
  url          = {https://openreview.net/forum?id=B1ckMDqlg}
}

@inproceedings {alpa,
author = {Lianmin Zheng and Zhuohan Li and Hao Zhang and Yonghao Zhuang and Zhifeng Chen and Yanping Huang and Yida Wang and Yuanzhong Xu and Danyang Zhuo and Eric P. Xing and Joseph E. Gonzalez and Ion Stoica},
title = {Alpa: Automating Inter- and {Intra-Operator} Parallelism for Distributed Deep Learning},
booktitle = {16th USENIX Symposium on Operating Systems Design and Implementation (OSDI 22)},
year = {2022},
isbn = {978-1-939133-28-1},
address = {Carlsbad, CA},
pages = {559--578},
url = {https://www.usenix.org/conference/osdi22/presentation/zheng-lianmin},
publisher = {USENIX Association},
month = jul
}

@inproceedings{megatron-lm,
author = {Narayanan, Deepak and Shoeybi, Mohammad and Casper, Jared and LeGresley, Patrick and Patwary, Mostofa and Korthikanti, Vijay and Vainbrand, Dmitri and Kashinkunti, Prethvi and Bernauer, Julie and Catanzaro, Bryan and Phanishayee, Amar and Zaharia, Matei},
title = {Efficient large-scale language model training on GPU clusters using megatron-LM},
year = {2021},
isbn = {9781450384421},
publisher = {Association for Computing Machinery},
address = {New York, NY, USA},
url = {https://doi.org/10.1145/3458817.3476209},
doi = {10.1145/3458817.3476209},
booktitle = {Proceedings of the International Conference for High Performance Computing, Networking, Storage and Analysis},
articleno = {58},
numpages = {15},
location = {St. Louis, Missouri},
series = {SC '21}
}

@misc{nccl,
  author       = {{NVIDIA}},
  title        = {NVIDIA Collective Communication Library (NCCL) Documentation},
  month        = jun,
  year         = 2025,
  howpublished = {\url{https://docs.nvidia.com/deeplearning/nccl/user-guide/docs/}},
}

@inproceedings {swing,
author = {Daniele De Sensi and Tommaso Bonato and David Saam and Torsten Hoefler},
title = {Swing: Short-cutting Rings for Higher Bandwidth Allreduce},
booktitle = {21st USENIX Symposium on Networked Systems Design and Implementation (NSDI 24)},
year = {2024},
isbn = {978-1-939133-39-7},
address = {Santa Clara, CA},
pages = {1445--1462},
url = {https://www.usenix.org/conference/nsdi24/presentation/de-sensi},
publisher = {USENIX Association},
month = apr
}

@inproceedings{flexflow,
 author = {Jia, Zhihao and Zaharia, Matei and Aiken, Alex},
 booktitle = {Proceedings of Machine Learning and Systems},
 editor = {A. Talwalkar and V. Smith and M. Zaharia},
 pages = {1--13},
 title = {Beyond Data and Model Parallelism for Deep Neural Networks.},
 url = {https://proceedings.mlsys.org/paper_files/paper/2019/file/b422680f3db0986ddd7f8f126baaf0fa-Paper.pdf},
 volume = {1},
 year = {2019}
}

@inproceedings{tofu,
author = {Wang, Minjie and Huang, Chien-chin and Li, Jinyang},
title = {Supporting Very Large Models using Automatic Dataflow Graph Partitioning},
year = {2019},
isbn = {9781450362818},
publisher = {Association for Computing Machinery},
address = {New York, NY, USA},
url = {https://doi.org/10.1145/3302424.3303953},
doi = {10.1145/3302424.3303953},
booktitle = {Proceedings of the Fourteenth EuroSys Conference 2019},
articleno = {26},
numpages = {17},
location = {Dresden, Germany},
series = {EuroSys '19}
}

@inproceedings{mist,
author = {Zhu, Zhanda and Giannoula, Christina and Andoorveedu, Muralidhar and Su, Qidong and Mangalam, Karttikeya and Zheng, Bojian and Pekhimenko, Gennady},
title = {Mist: Efficient Distributed Training of Large Language Models via Memory-Parallelism Co-Optimization},
year = {2025},
isbn = {9798400711961},
publisher = {Association for Computing Machinery},
address = {New York, NY, USA},
url = {https://doi.org/10.1145/3689031.3717461},
doi = {10.1145/3689031.3717461},
booktitle = {Proceedings of the Twentieth European Conference on Computer Systems},
pages = {1298–1316},
numpages = {19},
location = {Rotterdam, Netherlands},
series = {EuroSys '25}
}

@inproceedings {topoopt,
author = {Weiyang Wang and Moein Khazraee and Zhizhen Zhong and Manya Ghobadi and Zhihao Jia and Dheevatsa Mudigere and Ying Zhang and Anthony Kewitsch},
title = {{TopoOpt}: Co-optimizing Network Topology and Parallelization Strategy for Distributed Training Jobs},
booktitle = {20th USENIX Symposium on Networked Systems Design and Implementation (NSDI 23)},
year = {2023},
isbn = {978-1-939133-33-5},
address = {Boston, MA},
pages = {739--767},
url = {https://www.usenix.org/conference/nsdi23/presentation/wang-weiyang},
publisher = {USENIX Association},
month = apr
}

@inproceedings{
   liang2025torchtitan,
   title={TorchTitan: One-stop PyTorch native solution for production ready {LLM} pretraining},
   author={Wanchao Liang and Tianyu Liu and Less Wright and Will Constable and Andrew Gu and Chien-Chin Huang and Iris Zhang and Wei Feng and Howard Huang and Junjie Wang and Sanket Purandare and Gokul Nadathur and Stratos Idreos},
   booktitle={The Thirteenth International Conference on Learning Representations},
   year={2025},
   url={https://openreview.net/forum?id=SFN6Wm7YBI}
}

@inproceedings{ying2018image,
  author    = {Ying, Chris and Kumar, Sameer and Chen, Dehao and Wang, Tao and Cheng, Youlong},
  title     = {Image Classification at Supercomputer Scale},
  booktitle = {NeurIPS 2018 Workshop on Systems for Machine Learning},
  year      = {2018},
  url       = {https://arxiv.org/abs/1811.06992}
}

@inproceedings{hwang2026msccl,
  author = {Hwang, Changho and Cheng, Peng and Dathathri, Roshan and Jangda, Abhinav and Maleki, Saeed and Musuvathi, Madan and Saarikivi, Olli and Shah, Aashaka and Yang, Ziyue and Li, Binyang and Rocha, Caio and Zhou, Qinghua and Ghazimirsaeed, Mahdieh and Anantharamu, Sreevatsa and Jose, Jithin},
  title = {{MSCCL++}: Rethinking {GPU} Communication Abstractions for {AI} Inference},
  booktitle = {Proceedings of the 31st ACM International Conference on Architectural Support for Programming Languages and Operating Systems, Volume 2},
  pages = {1201--1215},
  year = {2026},
  month = mar,
  url = {https://www.microsoft.com/en-us/research/publication/msccl-rethinking-gpu-communication-abstractions-for-ai-inference/}
}

@article{qwen3,
title = {{Qwen3} Technical Report},
author = {Yang, An and Li, Anfeng and Yang, Baosong and Zhang, Beichen and Hui, Binyuan and Zheng, Bo and Yu, Bowen and Gao, Chang and others},
journal = {arXiv preprint arXiv:2505.09388},
year = {2025}
}

@article{llama3,
title = {The {Llama} 3 Herd of Models},
author = {Grattafiori, Aaron and Dubey, Abhimanyu and Jauhri, Abhinav and Pandey, Abhinav and Kadian, Abhishek and Al-Dahle, Ahmad and others},
journal = {arXiv preprint arXiv:2407.21783},
year = {2024}
}

@inproceedings {cassini,
author = {Sudarsanan Rajasekaran and Manya Ghobadi and Aditya Akella},
title = {{CASSINI}: {Network-Aware} Job Scheduling in Machine Learning Clusters},
booktitle = {21st USENIX Symposium on Networked Systems Design and Implementation (NSDI 24)},
year = {2024},
isbn = {978-1-939133-39-7},
address = {Santa Clara, CA},
pages = {1403--1420},
url = {https://www.usenix.org/conference/nsdi24/presentation/rajasekaran},
publisher = {USENIX Association},
month = apr
}

@inproceedings{crux,
author = {Cao, Jiamin and Guan, Yu and Qian, Kun and Gao, Jiaqi and Xiao, Wencong and Dong, Jianbo and Fu, Binzhang and Cai, Dennis and Zhai, Ennan},
title = {Crux: GPU-Efficient Communication Scheduling for Deep Learning Training},
year = {2024},
isbn = {9798400706141},
publisher = {Association for Computing Machinery},
address = {New York, NY, USA},
url = {https://doi.org/10.1145/3651890.3672239},
doi = {10.1145/3651890.3672239},
booktitle = {Proceedings of the ACM SIGCOMM 2024 Conference},
pages = {1–15},
numpages = {15},
location = {Sydney, NSW, Australia},
series = {ACM SIGCOMM '24}
}

@inproceedings{optimus,
author = {Peng, Yanghua and Bao, Yixin and Chen, Yangrui and Wu, Chuan and Guo, Chuanxiong},
title = {Optimus: an efficient dynamic resource scheduler for deep learning clusters},
year = {2018},
isbn = {9781450355841},
publisher = {Association for Computing Machinery},
address = {New York, NY, USA},
url = {https://doi.org/10.1145/3190508.3190517},
doi = {10.1145/3190508.3190517},
booktitle = {Proceedings of the Thirteenth EuroSys Conference},
articleno = {3},
numpages = {14},
location = {Porto, Portugal},
series = {EuroSys '18}
}

@inproceedings {gandiva,
author = {Wencong Xiao and Romil Bhardwaj and Ramachandran Ramjee and Muthian Sivathanu and Nipun Kwatra and Zhenhua Han and Pratyush Patel and Xuan Peng and Hanyu Zhao and Quanlu Zhang and Fan Yang and Lidong Zhou},
title = {Gandiva: Introspective Cluster Scheduling for Deep Learning},
booktitle = {13th USENIX Symposium on Operating Systems Design and Implementation (OSDI 18)},
year = {2018},
isbn = {978-1-939133-08-3},
address = {Carlsbad, CA},
pages = {595--610},
url = {https://www.usenix.org/conference/osdi18/presentation/xiao},
publisher = {USENIX Association},
month = oct
}

@inproceedings{tiresias,
author = {Gu, Juncheng and Chowdhury, Mosharaf and Shin, Kang G. and Zhu, Yibo and Jeon, Myeongjae and Qian, Junjie and Liu, Hongqiang and Guo, Chuanxiong},
title = {Tiresias: a GPU cluster manager for distributed deep learning},
year = {2019},
isbn = {9781931971492},
publisher = {USENIX Association},
address = {USA},
booktitle = {Proceedings of the 16th USENIX Conference on Networked Systems Design and Implementation},
pages = {485–500},
numpages = {16},
location = {Boston, MA, USA},
series = {NSDI'19}
}

@inproceedings {gavel,
author = {Deepak Narayanan and Keshav Santhanam and Fiodar Kazhamiaka and Amar Phanishayee and Matei Zaharia},
title = {{Heterogeneity-Aware} Cluster Scheduling Policies for Deep Learning Workloads},
booktitle = {14th USENIX Symposium on Operating Systems Design and Implementation (OSDI 20)},
year = {2020},
isbn = {978-1-939133-19-9},
pages = {481--498},
url = {https://www.usenix.org/conference/osdi20/presentation/narayanan-deepak},
publisher = {USENIX Association},
month = nov
}

@inproceedings {themis,
author = {Kshiteej Mahajan and Arjun Balasubramanian and Arjun Singhvi and Shivaram Venkataraman and Aditya Akella and Amar Phanishayee and Shuchi Chawla},
title = {Themis: Fair and Efficient {GPU} Cluster Scheduling },
booktitle = {17th USENIX Symposium on Networked Systems Design and Implementation (NSDI 20)},
year = {2020},
isbn = {978-1-939133-13-7},
address = {Santa Clara, CA},
pages = {289--304},
url = {https://www.usenix.org/conference/nsdi20/presentation/mahajan},
publisher = {USENIX Association},
month = feb
}

@inproceedings{muri,
	address = {New York, NY, USA},
	series = {{SIGCOMM} '22},
	title = {Multi-resource interleaving for deep learning training},
	isbn = {978-1-4503-9420-8},
	url = {https://dl.acm.org/doi/10.1145/3544216.3544224},
	doi = {10.1145/3544216.3544224},
	urldate = {2025-01-13},
	booktitle = {Proceedings of the {ACM} {SIGCOMM} 2022 {Conference}},
	publisher = {Association for Computing Machinery},
	author = {Zhao, Yihao and Liu, Yuanqiang and Peng, Yanghua and Zhu, Yibo and Liu, Xuanzhe and Jin, Xin},
	month = aug,
	year = {2022},
	pages = {428--440},
}

@inproceedings {synergy,
author = {Jayashree Mohan and Amar Phanishayee and Janardhan Kulkarni and Vijay Chidambaram},
title = {Looking Beyond {GPUs} for {DNN} Scheduling on {Multi-Tenant} Clusters},
booktitle = {16th USENIX Symposium on Operating Systems Design and Implementation (OSDI 22)},
year = {2022},
isbn = {978-1-939133-28-1},
address = {Carlsbad, CA},
pages = {579--596},
url = {https://www.usenix.org/conference/osdi22/presentation/mohan},
publisher = {USENIX Association},
month = jul
}

@inproceedings{sia,
	title = {Sia: {Heterogeneity}-aware, goodput-optimized {ML}-cluster scheduling},
	isbn = {9798400702297},
	url = {https://doi.org/10.1145/3600006.3613175},
	doi = {10.1145/3600006.3613175},
	booktitle = {Proceedings of the 29th {Symposium} on {Operating} {Systems} {Principles}},
	publisher = {Association for Computing Machinery},
	author = {Subramanya, Suhas Jayaram and Arfeen, Daiyaan and Lin, Shouxu and Qiao, Aurick and Jia, Zhihao and Ganger, Gregory R.},
	year = {2023},
	pages = {642--657},
}

@inproceedings{lyra,
	title = {Lyra: {Elastic} {Scheduling} for {Deep} {Learning} {Clusters}},
	isbn = {978-1-4503-9487-1},
	url = {https://doi-org.cmu.idm.oclc.org/10.1145/3552326.3587445},
	doi = {10.1145/3552326.3587445},
	booktitle = {Proceedings of the {Eighteenth} {European} {Conference} on {Computer} {Systems}},
	publisher = {Association for Computing Machinery},
	author = {Li, Jiamin and Xu, Hong and Zhu, Yibo and Liu, Zherui and Guo, Chuanxiong and Wang, Cong},
	year = {2023},
	pages = {835--850},
}

@article{firstfit,
author = {Choo, Hyunseung and Yoo, Seong-Moo and Youn, Hee Yong},
title = {Processor Scheduling and Allocation for 3D Torus Multicomputer Systems},
year = {2000},
issue_date = {May 2000},
publisher = {IEEE Press},
volume = {11},
number = {5},
issn = {1045-9219},
url = {https://doi.org/10.1109/71.852400},
doi = {10.1109/71.852400},
journal = {IEEE Trans. Parallel Distrib. Syst.},
month = may,
pages = {475–484},
numpages = {10}
}

@ARTICLE{noncontiguous,
  author={Lo, V. and Windisch, K.J. and Wanqian Liu and Nitzberg, B.},
  journal={IEEE Transactions on Parallel and Distributed Systems}, 
  title={Noncontiguous processor allocation algorithms for mesh-connected multicomputers}, 
  year={1997},
  volume={8},
  number={7},
  pages={712-726},
  doi={10.1109/71.598346}}

@inproceedings{sfc,
author = {Kwon, Oh-Kyoung and Kang, Ji-hoon and Lee, Seungchul and Kim, Wonjung and Song, Junehwa},
title = {Efficient Task-Mapping of Parallel Applications Using a Space-Filling Curve},
year = {2022},
isbn = {9781450398688},
publisher = {Association for Computing Machinery},
address = {New York, NY, USA},
url = {https://doi.org/10.1145/3559009.3569657},
doi = {10.1145/3559009.3569657},
booktitle = {Proceedings of the International Conference on Parallel Architectures and Compilation Techniques},
pages = {384–397},
numpages = {14},
location = {Chicago, Illinois},
series = {PACT '22}
}

@inproceedings{sparrow,
author = {Ousterhout, Kay and Wendell, Patrick and Zaharia, Matei and Stoica, Ion},
title = {Sparrow: distributed, low latency scheduling},
year = {2013},
isbn = {9781450323888},
publisher = {Association for Computing Machinery},
address = {New York, NY, USA},
url = {https://doi.org/10.1145/2517349.2522716},
doi = {10.1145/2517349.2522716},
booktitle = {Proceedings of the Twenty-Fourth ACM Symposium on Operating Systems Principles},
pages = {69–84},
numpages = {16},
location = {Farminton, Pennsylvania},
series = {SOSP '13}
}

@inproceedings{tetrisched,
author = {Tumanov, Alexey and Zhu, Timothy and Park, Jun Woo and Kozuch, Michael A. and Harchol-Balter, Mor and Ganger, Gregory R.},
title = {TetriSched: global rescheduling with adaptive plan-ahead in dynamic heterogeneous clusters},
year = {2016},
isbn = {9781450342407},
publisher = {Association for Computing Machinery},
address = {New York, NY, USA},
url = {https://doi.org/10.1145/2901318.2901355},
doi = {10.1145/2901318.2901355},
booktitle = {Proceedings of the Eleventh European Conference on Computer Systems},
articleno = {35},
numpages = {16},
location = {London, United Kingdom},
series = {EuroSys '16}
}

@inproceedings{borg,
author = {Verma, Abhishek and Pedrosa, Luis and Korupolu, Madhukar and Oppenheimer, David and Tune, Eric and Wilkes, John},
title = {Large-scale cluster management at Google with Borg},
year = {2015},
isbn = {9781450332385},
publisher = {Association for Computing Machinery},
address = {New York, NY, USA},
url = {https://doi.org/10.1145/2741948.2741964},
doi = {10.1145/2741948.2741964},
booktitle = {Proceedings of the Tenth European Conference on Computer Systems},
articleno = {18},
numpages = {17},
location = {Bordeaux, France},
series = {EuroSys '15}
}

@inproceedings{borg-ng,
author = {Tirmazi, Muhammad and Barker, Adam and Deng, Nan and Haque, Md E. and Qin, Zhijing Gene and Hand, Steven and Harchol-Balter, Mor and Wilkes, John},
title = {Borg: the next generation},
year = {2020},
isbn = {9781450368827},
publisher = {Association for Computing Machinery},
address = {New York, NY, USA},
url = {https://doi.org/10.1145/3342195.3387517},
doi = {10.1145/3342195.3387517},
booktitle = {Proceedings of the Fifteenth European Conference on Computer Systems},
articleno = {30},
numpages = {14},
location = {Heraklion, Greece},
series = {EuroSys '20}
}

@article{k8s,
author = {Burns, Brendan and Grant, Brian and Oppenheimer, David and Brewer, Eric and Wilkes, John},
title = {Borg, Omega, and Kubernetes},
year = {2016},
issue_date = {May 2016},
publisher = {Association for Computing Machinery},
address = {New York, NY, USA},
volume = {59},
number = {5},
issn = {0001-0782},
url = {https://doi.org/10.1145/2890784},
doi = {10.1145/2890784},
journal = {Commun. ACM},
month = apr,
pages = {50–57},
numpages = {8}
}

@inproceedings{yarn,
author = {Vavilapalli, Vinod Kumar and Murthy, Arun C. and Douglas, Chris and Agarwal, Sharad and Konar, Mahadev and Evans, Robert and Graves, Thomas and Lowe, Jason and Shah, Hitesh and Seth, Siddharth and Saha, Bikas and Curino, Carlo and O'Malley, Owen and Radia, Sanjay and Reed, Benjamin and Baldeschwieler, Eric},
title = {Apache Hadoop YARN: yet another resource negotiator},
year = {2013},
isbn = {9781450324281},
publisher = {Association for Computing Machinery},
address = {New York, NY, USA},
url = {https://doi.org/10.1145/2523616.2523633},
doi = {10.1145/2523616.2523633},
booktitle = {Proceedings of the 4th Annual Symposium on Cloud Computing},
articleno = {5},
numpages = {16},
location = {Santa Clara, California},
series = {SOCC '13}
}

@inproceedings {mesos,
author = {Benjamin Hindman and Andy Konwinski and Matei Zaharia and Ali Ghodsi and Anthony D. Joseph and Randy Katz and Scott Shenker and Ion Stoica},
title = {Mesos: A Platform for {Fine-Grained} Resource Sharing in the Data Center},
booktitle = {8th USENIX Symposium on Networked Systems Design and Implementation (NSDI 11)},
year = {2011},
address = {Boston, MA},
url = {https://www.usenix.org/conference/nsdi11/mesos-platform-fine-grained-resource-sharing-data-center},
publisher = {USENIX Association},
month = mar
}

@InProceedings{slurm,
author="Yoo, Andy B.
and Jette, Morris A.
and Grondona, Mark",
editor="Feitelson, Dror
and Rudolph, Larry
and Schwiegelshohn, Uwe",
title="SLURM: Simple Linux Utility for Resource Management",
booktitle="Job Scheduling Strategies for Parallel Processing",
year="2003",
publisher="Springer Berlin Heidelberg",
address="Berlin, Heidelberg",
pages="44--60",
isbn="978-3-540-39727-4"
}

@inproceedings{alps,
author = {Karo, Michael and Lagerstrom, Richard and Kohnke, Marlys and Albing, Carl},
title = {The Application Level Placement Scheduler},
booktitle = {Proceedings of the Cray User Group Meeting (CUG)},
address = {Lugano, Switzerland},
year = {2006}
}

@article{satoshi,
author = {Fujita, Satoshi and Hada, Takeshi},
title = {Two-dimensional on-line bin packing problem with rotatable items},
year = {2002},
issue_date = {30 October 2002},
publisher = {Elsevier Science Publishers Ltd.},
address = {GBR},
volume = {289},
number = {2},
issn = {0304-3975},
url = {https://doi.org/10.1016/S0304-3975(01)00410-8},
doi = {10.1016/S0304-3975(01)00410-8},
journal = {Theor. Comput. Sci.},
month = oct,
pages = {939–952},
numpages = {14}
}

@article{epstein,
title = {Two-dimensional online bin packing with rotation},
journal = {Theoretical Computer Science},
volume = {411},
number = {31},
pages = {2899-2911},
year = {2010},
issn = {0304-3975},
doi = {https://doi.org/10.1016/j.tcs.2010.04.021},
url = {https://www.sciencedirect.com/science/article/pii/S0304397510002161},
author = {Leah Epstein},
}

@article{ffd,
title = {Tight absolute bound for First Fit Decreasing bin-packing: {$FFD(L) \leq 11/9\,OPT(L) + 6/9$}},
journal = {Theoretical Computer Science},
volume = {510},
pages = {13-61},
year = {2013},
issn = {0304-3975},
doi = {https://doi.org/10.1016/j.tcs.2013.09.007},
url = {https://www.sciencedirect.com/science/article/pii/S0304397513006774},
author = {Gy{\"o}rgy D{\'o}sa and Rongheng Li and Xin Han and Zsolt Tuza},
}

@inproceedings{mc1x1,
author = {Mache, Jens and Lo, Virginia and Windisch, Kurt},
title = {Minimizing Message-Passing Contention in Fragmentation-Free Processor Allocation},
year = {1997},
booktitle = {Proceedings of the 10th International Conference on Parallel and Distributed Computing Systems (PDCS)},
pages = {120--124}
}

@inproceedings{srpt,
  author = {Bansal, Nikhil and Harchol-Balter, Mor},
  title = {Analysis of {SRPT} scheduling: investigating unfairness},
  booktitle = {Proceedings of the 2001 ACM SIGMETRICS International Conference on Measurement and Modeling of Computer Systems},
  year = {2001},
  pages = {279--290},
  doi = {10.1145/378420.378792},
}

@misc{public_ml_traces,
  author       = {Chen, Shawn},
  title        = {Public {ML} traces},
  month        = jan,
  year         = 2025,
  howpublished = {\url{https://github.com/shuoshuc/public-ml-traces}},
}

@inproceedings {philly,
author = {Myeongjae Jeon and Shivaram Venkataraman and Amar Phanishayee and Junjie Qian and Wencong Xiao and Fan Yang},
title = {Analysis of {Large-Scale} {Multi-Tenant} {GPU} Clusters for {DNN} Training Workloads},
booktitle = {2019 USENIX Annual Technical Conference (USENIX ATC 19)},
year = {2019},
isbn = {978-1-939133-03-8},
address = {Renton, WA},
pages = {947--960},
url = {https://www.usenix.org/conference/atc19/presentation/jeon},
publisher = {USENIX Association},
month = jul
}

@inproceedings {mlaas,
author = {Qizhen Weng and Wencong Xiao and Yinghao Yu and Wei Wang and Cheng Wang and Jian He and Yong Li and Liping Zhang and Wei Lin and Yu Ding},
title = {{MLaaS} in the Wild: Workload Analysis and Scheduling in {Large-Scale} Heterogeneous {GPU} Clusters},
booktitle = {19th USENIX Symposium on Networked Systems Design and Implementation (NSDI 22)},
year = {2022},
isbn = {978-1-939133-27-4},
address = {Renton, WA},
pages = {945--960},
url = {https://www.usenix.org/conference/nsdi22/presentation/weng},
publisher = {USENIX Association},
month = apr
}

@inproceedings {acme,
author = {Qinghao Hu and Zhisheng Ye and Zerui Wang and Guoteng Wang and Meng Zhang and Qiaoling Chen and Peng Sun and Dahua Lin and Xiaolin Wang and Yingwei Luo and Yonggang Wen and Tianwei Zhang},
title = {Characterization of Large Language Model Development in the Datacenter},
booktitle = {21st USENIX Symposium on Networked Systems Design and Implementation (NSDI 24)},
year = {2024},
isbn = {978-1-939133-39-7},
address = {Santa Clara, CA},
pages = {709--729},
url = {https://www.usenix.org/conference/nsdi24/presentation/hu},
publisher = {USENIX Association},
month = apr
}

@inproceedings{helios,
author = {Hu, Qinghao and Sun, Peng and Yan, Shengen and Wen, Yonggang and Zhang, Tianwei},
title = {Characterization and prediction of deep learning workloads in large-scale GPU datacenters},
year = {2021},
isbn = {9781450384421},
publisher = {Association for Computing Machinery},
address = {New York, NY, USA},
url = {https://doi.org/10.1145/3458817.3476223},
doi = {10.1145/3458817.3476223},
booktitle = {Proceedings of the International Conference for High Performance Computing, Networking, Storage and Analysis},
articleno = {104},
numpages = {15},
location = {St. Louis, Missouri},
series = {SC '21}
}

@article{tpuv2,
author = {Jouppi, Norman P. and Yoon, Doe Hyun and Kurian, George and Li, Sheng and Patil, Nishant and Laudon, James and Young, Cliff and Patterson, David},
title = {A domain-specific supercomputer for training deep neural networks},
year = {2020},
issue_date = {July 2020},
publisher = {Association for Computing Machinery},
address = {New York, NY, USA},
volume = {63},
number = {7},
issn = {0001-0782},
url = {https://doi-org.cmu.idm.oclc.org/10.1145/3360307},
doi = {10.1145/3360307},
journal = {Commun. ACM},
month = jun,
pages = {67–78},
numpages = {12}
}

@inproceedings{tpuv4,
author = {Jouppi, Norm and Kurian, George and Li, Sheng and Ma, Peter and Nagarajan, Rahul and Nai, Lifeng and Patil, Nishant and Subramanian, Suvinay and Swing, Andy and Towles, Brian and Young, Clifford and Zhou, Xiang and Zhou, Zongwei and Patterson, David A},
title = {TPU v4: An Optically Reconfigurable Supercomputer for Machine Learning with Hardware Support for Embeddings},
year = {2023},
isbn = {9798400700958},
publisher = {Association for Computing Machinery},
address = {New York, NY, USA},
url = {https://doi.org/10.1145/3579371.3589350},
doi = {10.1145/3579371.3589350},
booktitle = {Proceedings of the 50th Annual International Symposium on Computer Architecture},
articleno = {82},
numpages = {14},
location = {Orlando, FL, USA},
series = {ISCA '23}
}

@inproceedings {resiliency_at_scale,
author = {Yazhou Zu and Alireza Ghaffarkhah and Hoang-Vu Dang and Brian Towles and Steven Hand and Safeen Huda and Adekunle Bello and Alexander Kolbasov and Arash Rezaei and Dayou Du and Steve Lacy and Hang Wang and Aaron Wisner and Chris Lewis and Henri Bahini},
title = {Resiliency at Scale: Managing {Google{\textquoteright}s} {TPUv4} Machine Learning Supercomputer},
booktitle = {21st USENIX Symposium on Networked Systems Design and Implementation (NSDI 24)},
year = {2024},
isbn = {978-1-939133-39-7},
address = {Santa Clara, CA},
pages = {761--774},
url = {https://www.usenix.org/conference/nsdi24/presentation/zu},
publisher = {USENIX Association},
month = apr
}

@misc{trainium1,
    author = {{AWS}},
    year  = {2025},
    title = {{Amazon EC2 Trn1 Architecture}},
    howpublished = {\url{https://awsdocs-neuron.readthedocs-hosted.com/en/v2.23.0/general/arch/neuron-hardware/trn1-arch.html}},
}

@misc{trainium2,
    author = {{AWS}},
    year  = {2025},
    title = {{Amazon EC2 Trn2 Architecture}},
    howpublished = {\url{https://awsdocs-neuron.readthedocs-hosted.com/en/v2.23.0/general/arch/neuron-hardware/trn2-arch.html}},
}

@inproceedings{neuron,
author = {Fu, Xinwei and Zhang, Zhen and Fan, Haozheng and Huang, Guangtai and El-Shabani, Mohammad and Huang, Randy and Solanki, Rahul and Wu, Fei and Diamant, Ron and Wang, Yida},
title = {Distributed Training of Large Language Models on AWS Trainium},
year = {2024},
isbn = {9798400712869},
publisher = {Association for Computing Machinery},
address = {New York, NY, USA},
url = {https://doi.org/10.1145/3698038.3698535},
doi = {10.1145/3698038.3698535},
booktitle = {Proceedings of the 2024 ACM Symposium on Cloud Computing},
pages = {961–976},
numpages = {16},
location = {Redmond, WA, USA},
series = {SoCC '24}
}

@INPROCEEDINGS{blackhole,
  author={Vasiljevic, Jasmina and Capalija, Davor},
  booktitle={2024 IEEE Hot Chips 36 Symposium (HCS)}, 
  title={Blackhole \& TT-Metalium: The Standalone AI Computer and its Programming Model}, 
  year={2024},
  volume={},
  number={},
  pages={1-30},
  doi={10.1109/HCS61935.2024.10664810}
}

@INPROCEEDINGS{wse3,
  author={Lie, Sean},
  booktitle={2024 IEEE Hot Chips 36 Symposium (HCS)}, 
  title={Wafer-Scale AI: GPU Impossible Performance}, 
  year={2024},
  volume={},
  number={},
  pages={1-71},
  doi={10.1109/HCS61935.2024.10664673}}

@misc{bow,
    author = {{Graphcore}},
    year  = {2024},
    title = {{Bow Pod64 Reference Design Datasheet}},
    howpublished = {\url{https://docs.graphcore.ai/projects/bow-pod64-datasheet/en/2.1.0/product-description.html}},
}

@INPROCEEDINGS{dojo,
  author={Talpes, Emil and Williams, Douglas and Sarma, Debjit Das},
  booktitle={2022 IEEE Hot Chips 34 Symposium (HCS)}, 
  title={DOJO: The Microarchitecture of Tesla’s Exa-Scale Computer}, 
  year={2022},
  volume={},
  number={},
  pages={1-28},
  doi={10.1109/HCS55958.2022.9895534}}

@inproceedings{switch-less-dragonfly,
author = {Feng, Yinxiao and Ma, Kaisheng},
title = {Switch-Less Dragonfly on Wafers: A Scalable Interconnection Architecture based on Wafer-Scale Integration},
year = {2024},
isbn = {9798350352917},
publisher = {IEEE Press},
url = {https://doi.org/10.1109/SC41406.2024.00102},
doi = {10.1109/SC41406.2024.00102},
booktitle = {Proceedings of the International Conference for High Performance Computing, Networking, Storage, and Analysis},
articleno = {96},
numpages = {17},
location = {Atlanta, GA, USA},
series = {SC '24}
}

@article{ubmesh,
  title = {{UB-Mesh}: A Hierarchically Localized {nD-FullMesh} Data Center Network Architecture},
  author = {Liao, Heng and Liu, Bingyang and Chen, Xianping and Guo, Zhigang and Cheng, Chuanning and Wang, Jianbing and Chen, Xiangyu and Dong, Peng and Meng, Rui and Liu, Wenjie and Zhou, Zhe and Zhang, Ziyang and Gai, Yuhang and Qian, Cunle and Xiong, Yi and Cheng, Zhongwu and Xia, Jing and Ma, Yuli and Chen, Xi and Du, Wenhua and Xiao, Shizhong and Li, Chungang and Qin, Yong and Xiong, Liudong and Yu, Zhou and Chen, Lv and Chen, Lei and Wang, Buyun and Wu, Pei and Gao, Junen and Li, Xiaochu and He, Jian and Yan, Shizhuan and McColl, Bill},
  journal = {IEEE Micro},
  volume = {45},
  number = {5},
  pages = {20--29},
  year = {2025},
  doi = {10.1109/MM.2025.3592688}
}

@inproceedings{morphlux,
author = {Kumar, Abhishek Vijaya and Ding, Eric and Devraj, Arjun and Bunandar, Darius and Singh, Rachee},
title = {Reconfigurable Torus Fabrics for Multi-tenant {ML}},
year = {2026},
publisher = {Association for Computing Machinery},
address = {New York, NY, USA},
url = {https://doi.org/10.1145/3779212.3790238},
doi = {10.1145/3779212.3790238},
booktitle = {Proceedings of the 31st ACM International Conference on Architectural Support for Programming Languages and Operating Systems, Volume 2},
pages = {1547--1565},
numpages = {19},
location = {Pittsburgh, PA, USA},
series = {ASPLOS '26}
}

@misc{tpu8,
    author = {Gupta, Diwakar and Mugazambi, Sabastian},
    year  = {2026},
    month = apr,
    title = {{Inside the eighth-generation TPU: An architecture deep dive}},
    note = {Google Cloud Blog},
    howpublished = {\url{https://cloud.google.com/blog/products/compute/tpu-8t-and-tpu-8i-technical-deep-dive}},
}

@misc{nvidia-l40,
  author = {{NVIDIA}},
  title = {{NVIDIA L40 GPU Datasheet}},
  year = {2023},
  month = jan,
  howpublished = {\url{https://images.nvidia.com/content/Solutions/data-center/vgpu-L40-datasheet.pdf}},
  note = {Accessed 2026-09-12}
}

@misc{polatis-6000,
  author = {{HUBER+SUHNER Polatis}},
  title = {{Series 6000 Network Optical Switch}},
  howpublished = {\url{https://www.polatis.com/polatis-series-6000-optical-matrix-switch-192x192-sdn-enabled-industry-leading-performance-lowest-loss-switches.asp}},
  note = {Accessed 2026-09-12}
}

@misc{gcp-tpuv4-docs,
title = {{TPU} v4},
author = {{Google Cloud}},
howpublished = {\url{https://docs.cloud.google.com/tpu/docs/v4}},
year = {2026},
note = {Accessed 2026-09-16}
}

\clearpage
\nobalance
\appendix
\noindent{\normalfont\large\bfseries Appendix}\par\nobreak\vspace{-5.9pt}\nobreak
\section{Extended results on hardware testbed}
\label{app:testbed-extended}
\suppressfloats[t]

\subsection{Alternative six-GPU placements}
\label{app:testbed-six-placements}
We evaluate four configurations of the six-GPU Qwen3 job on four servers:
the original ring $0\to2\to3\to5\to7\to6\to0$
(Figure~\ref{fig:six-original}), alternative 1,
$0\to1\to3\to5\to7\to6\to0$ (Figure~\ref{fig:six-alt1}), and alternative 2,
$0\to1\to7\to5\to3\to2\to0$ (Figure~\ref{fig:six-alt2}).
Alternative 3 (Figure~\ref{fig:six-alt3}) retains the original placement but
routes communication
between GPU~6 and~7 through an OCS circuit between two local NICs, emulating the scenario where 
the two ranks (6 and 7) sit on the opposite surfaces in a cube, not neighboring each other in a larger cluster.
Alternative 3 therefore has five OCS links
and one PCIe link, as opposed to the original four OCS links and two PCIe links.
A separate 1B-parameter Llama~\cite{llama3} training job (Job 2) runs continuously on GPU~4
with 16 layers, batch size~1, and sequence length~256.
Job 1 uses the same size-reduced Qwen3 configuration across placements:
six layers, 14.46M parameters, width~384, global batch size~6, and sequence
length~96. We measure DP=6 and TP=6 separately.

\begin{figure}[t]
  \centering
  \includegraphics[width=3.33in]{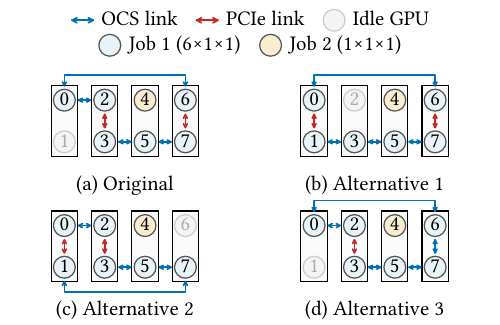}
  \caption{Six-GPU Qwen3 placements with a concurrent Llama job on GPU~4.}
  \label{fig:testbed-six-placements}
  \panellabel{fig:six-original}\panellabel{fig:six-alt1}
  \panellabel{fig:six-alt2}\panellabel{fig:six-alt3}

  \medskip
  \centering
  \includegraphics[width=3.33in]{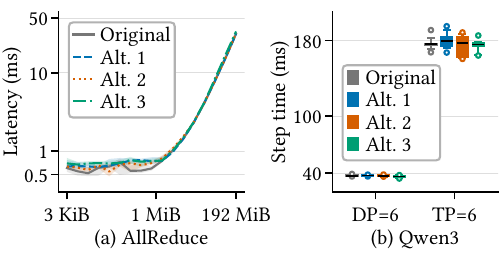}
  \caption{Performance of the four different placements.
  (a) Median AllReduce latency over
  20 repetitions per tensor size, with p5--p95 shading. (b) Boxplots of
  training-step latency across ten measured steps.}
  \label{fig:testbed-six-placements-perf}
  \panellabel{fig:six-allreduce}\panellabel{fig:six-step}
\end{figure}

\begin{figure}[!t]
  \centering
  \includegraphics[width=3.33in]{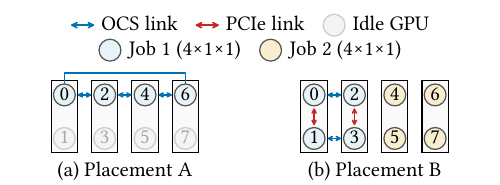}
  \caption{Two placements of the DeepSeek-V3 job.}
  \label{fig:testbed-experiment-1}
  \panellabel{fig:fold-a}\panellabel{fig:fold-b}

  \medskip
  \centering
  \includegraphics[width=3.33in]{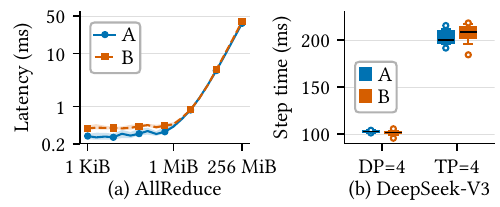}
  \caption{Performance of placements A and B of
  Figure~\ref{fig:testbed-experiment-1}. (a) Median AllReduce latency
  over 20 repetitions per tensor size. (b) Boxplot of training-step
  latency over ten repetitions.}
  \label{fig:testbed-experiment-1-perf}
  \panellabel{fig:fold-allreduce}\panellabel{fig:fold-step}
\end{figure}

Figure~\ref{fig:testbed-six-placements-perf} compares alternatives 1, 2,
and 3 with the original placement. At 192\,MiB, their median AllReduce latencies
are 31.42, 32.14, and 33.81\,ms, respectively, compared with 31.54\,ms
for the original placement (Figure~\ref{fig:six-allreduce}). Median DP step
times are 37.39, 37.18, and
36.31\,ms for alternatives 1, 2, and 3, versus 37.20\,ms for the original;
corresponding TP times are 179.74, 177.26, and 175.56\,ms, versus
176.26\,ms (Figure~\ref{fig:six-step}). Across all three alternatives, workload medians differ
from the original by less than 2.5\%, and their p5--p95 ranges overlap
those of the original. These measurements suggest that (1) all three
\SYSNAME-generated alternative placements have performance comparable to the
original placement, and (2) despite having heterogeneous link bandwidth, the
number of bottleneck links does not affect the collective communication
performance, hence placement does not need to worry about this.

\subsection{Homogeneous versus heterogeneous bandwidth}
\label{app:testbed-experiment-1}
We fold a 1D $4\times1$ DeepSeek-V3 training job running data/tensor parallelism
into a 2D $2\times2$ job. Figure~\ref{fig:testbed-experiment-1} shows the two
placements. Placement A (Figure~\ref{fig:fold-a}), the original 1D ring
$0\to2\to4\to6\to0$, crosses servers at every hop, so all four of its links are
OCS links. Folding maps it onto placement B (Figure~\ref{fig:fold-b}), the
$2\times2$ ring $0\to2\to3\to1\to0$, which keeps two OCS
links and replaces the other two with intra-server PCIe links. Since an OCS link
carries 100\,Gb/s against the PCIe link's 512\,Gb/s
(\S\ref{sec:rfold-testbed}), placement A has homogeneous bandwidth with every
link slow, whereas placement B is heterogeneous with only half of its links
slow.

We first measure AllReduce performance on the two physical topologies, then
profile the workload's per-iteration latency on both.
Figure~\ref{fig:fold-allreduce} shows that the two rings perform
almost identically at frequently used message sizes (2 to 256\,MiB), where
their median latencies differ by less than 8.3\%. The one exception is
below 2\,MiB, where placement B is 1.11--1.52$\times$ slower, although the
absolute gap stays near 0.1\,ms; latency in that regime is set by per-transfer
overheads rather than by link bandwidth. The workload follows the AllReduce
measurements: median per-iteration latency changes by -1.1\% and +4\% for DP and
TP, respectively (Figure~\ref{fig:fold-step}).

Replacing half of the slow links with fast ones therefore buys almost nothing. A
ring collective passes every chunk over every link in turn, so its completion
time is dictated by the slow links that remain, and the two surviving OCS links
still carry the whole collective. Appendix~\ref{app:ring-model} makes this precise: the
number and placement of the slow links leave the bandwidth term of the
completion time unchanged and move only a bounded additive latency, so the
relative gap between two placements shrinks as the message grows. The
measurements follow that pattern, differing below 2\,MiB and converging above
it.

\section{Contention modeling in a 1D ring}
\label{app:ring-model}

\begin{table}[t]
  \centering
  \small
  \caption{Notation for the ring contention model. Bandwidths in the
  equations are measured in bytes/s.}
  \label{app:ring-notation}
  \renewcommand{\arraystretch}{1.05}
  \begin{tabularx}{\linewidth}{@{}lX@{}}
    \toprule
    Symbol & Definition \\
    \midrule
    $S,\ R$ & Tensor size in bytes and number of ring nodes. \\
    $K,\ q$ & Hops per phase, $K=R-1$; logical chunk size, $q=S/R$. \\
    $B_f,\ B_s$ & Fast- and slow-link payload bandwidths; $B_f=B_{\mathrm{net}}$. \\
    $B_i$ & Payload bandwidth available to the job on link $i$. \\
    $B_{\mathrm{mem}}$ & Memory bandwidth for reduction. \\
    $T_{\mathrm{prop}}$ & Per-link propagation delay. \\
    $N,\ M$ & Slow links in the ring; jobs sharing a contended link. \\
    $a,\ \Delta$ & $a=q/B_f$; extra slow-hop time $\Delta=q/B_s-q/B_f$. \\
    $P_j,\ n_{P_j}$ & Route of logical stream $j$ and slow links on that route. \\
    $r_j,\ m_i(t)$ & Stream rate; number of backlogged streams on link $i$. \\
    $\sigma$ & Maximum forwarded slice size, independent of $S$. \\
    $\theta_i$ & Bounded per-hop service latency, including propagation and slice forwarding. \\
    $L_{\phi,N}$ & Maximum route latency in phase $\phi$, for a given slow-link placement. \\
    $\Lambda_N$ & Combined phase latency budget, $L_{\mathrm{RS},N}+L_{\mathrm{AG},N}$. \\
    $\epsilon_N(S)$ & Completion-time overhead above the bottleneck service time. \\
    $T_N(S)$ & Full AllReduce completion time with $N$ slow links. \\
    \bottomrule
  \end{tabularx}
\end{table}

Table~\ref{app:ring-notation} defines the notation. An $R$-node ring
AllReduce consists of ReduceScatter and AllGather. Each phase
transfers $R$ logical chunks of size $q=S/R$ along routes of $K=R-1$
links. Every link carries $Kq$ bytes per phase. Completion means that
every participant has the full reduced tensor.

\subsection{Contention on a chunk's path}
\label{app:ring-path}

Suppose $N$ links are contended and $M$ continuously backlogged jobs
share each contended link equally. The observed job receives
$B_s=B_{\mathrm{net}}/M$. An isolated transfer of $x$ bytes takes
$Mx/B_{\mathrm{net}}$ instead of $x/B_{\mathrm{net}}$; for a chunk,
the additional serialization delay is
\begin{equation}
  \Delta=\frac{q}{B_s}-\frac{q}{B_{\mathrm{net}}}
  =\frac{(M-1)S}{R B_{\mathrm{net}}}.
  \label{app:ring-single-link}
\end{equation}
The same bandwidth reduction can arise from a physically slower link,
in which case $B_s$ is specified directly rather than inferred from $M$.

In the usual chunk-level latency model, each step incurs propagation
and serialization delay, and ReduceScatter additionally incurs
$q/B_{\mathrm{mem}}$ for reduction. Its uncontended latency is
\begin{align}
  T_{\mathrm{ideal}}
  &=K\left(T_{\mathrm{prop}}+a+\frac{q}{B_{\mathrm{mem}}}\right)
    \notag\\
  &\quad+K(T_{\mathrm{prop}}+a) \notag\\
  &=K\left(2T_{\mathrm{prop}}+2a+\frac{q}{B_{\mathrm{mem}}}\right).
  \label{app:ring-ideal}
\end{align}

If a chunk is forwarded only after complete reception, the
serialization time along an $L$-link path containing $n_P$ slow
links, without queueing, is $La+n_P\Delta$.
Applying this additive estimate to two phase paths that each
cross $n_P$ slow links gives
\begin{align}
  \widehat{T}_{\mathrm{extra}}
  &=2n_P\Delta
    =\frac{2n_P(M-1)S}{R B_{\mathrm{net}}}, \notag\\
  \widehat{T}_{\mathrm{AR}}
  &=T_{\mathrm{ideal}}+\widehat{T}_{\mathrm{extra}}.
  \label{app:ring-path-estimate}
\end{align}
When $n_P=N$, the extra term is $2N(M-1)S/(R B_{\mathrm{net}})$.
In general, $n_P$ differs from the ring-wide count $N$ because
a chunk crosses only $R-1$ links per phase.

This estimate omits interactions among overlapping transfers.
An earlier chunk can still occupy a slow link when another arrives,
so their data must share its capacity. Conversely, when a received
portion can be forwarded before the entire logical chunk arrives,
successive hops overlap. Capturing both effects requires specifying
the forwarding granularity as well as the bandwidth-sharing rule.

\subsection{Bandwidth-only model with queueing and ring dependencies}
\label{app:ring-bandwidth}

We model each logical chunk as a stream of bytes or bounded-size
slices. A node forwards a received portion as soon as that portion
is available; it does not wait for all $q$ bytes. The bytes within
each stream remain ordered. Reduction is likewise incremental and
is assumed to keep pace with communication.

In each phase, stream $j$ carries $q$ bytes over route $P_j$.
Exactly $K$ streams traverse each link. Links have independent,
fixed payload capacities, and service is shared equally among
backlogged streams. Thus, with $m_i(t)\le K$ active streams,
each backlogged stream receives rate
\begin{equation}
  \frac{B_i}{m_i(t)}\ge\frac{B_i}{K}.
  \label{app:ring-fair-share}
\end{equation}
Buffers, credits, and receiver service must be sufficient to sustain
this guarantee. Inter-job contention is already incorporated in $B_i$.

\textbf{Ideal streaming limit.}
First ignore propagation and slice-forwarding latency. Let
$B_s=\min_i B_i$. Every bottleneck link carries $Kq$ bytes,
so one phase requires at least $Kq/B_s$ time.
The constant stream rates $r_j=B_s/K$ satisfy every link constraint:
\begin{equation}
  \sum_{j:\,i\in P_j}r_j=B_s\le B_i.
  \label{app:ring-capacity}
\end{equation}
With immediate fluid forwarding, these rates respect the ring
dependencies. Equal sharing provides each stream at least the
corresponding per-hop rate guarantee in
Eq.~\ref{app:ring-fair-share}; all $q$ bytes can therefore
reach their destination within $Kq/B_s$.
The capacity lower bound is attained:
\begin{equation}
  T_{\mathrm{phase}}=\frac{Kq}{B_s},\qquad
  T_N(S)=\frac{2(R-1)S}{R B_s},\quad N\ge1.
  \label{app:ring-ideal-streaming}
\end{equation}
The two phases are taken sequentially, with all streams ready at
each phase's start. One or more equally slow links give the same
completion time in this ideal limit, including under fluid sharing.

The streaming assumption is essential. If a hop releases data only
after an entire $S/R$-byte chunk completes, equal sharing can delay
downstream work by an amount proportional to $S$. That model need
not have the invariance in Eq.~\ref{app:ring-ideal-streaming}.

\subsection{Propagation and finite forwarding granularity}
\label{app:ring-latency}

To model a finite pipeline, associate link $i$ with a latency
$\theta_i$ that includes propagation and bounded forwarding and
scheduling costs; it may differ across phases and placements.
A backlogged stream is assumed to receive the
rate-latency service guarantee
\begin{equation}
  \beta_i(t)=\frac{B_i}{K}[t-\theta_i]_+,
  \qquad [x]_+=\max\{x,0\}.
  \label{app:ring-service}
\end{equation}
This specifies a minimum service guarantee, not the actual
cumulative departure curve. Crucially, $\theta_i$ is bounded
independently of the tensor size $S$. With ideal byte forwarding,
it can consist only of propagation; with slices of maximum size
$\sigma$, it also covers bounded packetization and forwarding delays.

\textbf{Completion-time bound.}
Concatenating rate-latency services preserves the minimum rate
and adds their latency terms~\cite{leBoudecThiranNetworkCalculus}.
For phase $\phi$, define
\begin{equation}
  L_{\phi,N}=\max_j\sum_{i\in P_j}\theta_i.
  \label{app:ring-route-latency}
\end{equation}
Each $q$-byte stream then finishes within $Kq/B_s+L_{\phi,N}$.
Together with the bottleneck workload lower bound, this gives
\begin{equation}
  \frac{Kq}{B_s}
  \le T_{\phi,N}(S)
  \le \frac{Kq}{B_s}+L_{\phi,N}.
  \label{app:ring-phase-bound}
\end{equation}
Bounded phase initialization costs can be represented as first-hop
service latency.
For the two phases,
\begin{align}
  T_N(S)&=\frac{2(R-1)S}{R B_s}+\epsilon_N(S), \notag\\
  0&\le\epsilon_N(S)\le\Lambda_N, \notag\\
  \Lambda_N&=L_{\mathrm{RS},N}+L_{\mathrm{AG},N}.
  \label{app:ring-completion}
\end{align}

The number and placement of slow links can change the bounded
latency term, but not the coefficient of $S$ under these assumptions.
For two configurations with $N$ and $N'$ slow links and the same $B_s$,
let $\Lambda_*=\max\{\Lambda_N,\Lambda_{N'}\}$. Then
\begin{align}
  |T_{N'}(S)-T_N(S)|&\le\Lambda_*, \notag\\
  \frac{|T_{N'}(S)-T_N(S)|}{T_N(S)}
  &\le\frac{R B_s\Lambda_*}{2(R-1)S}.
  \label{app:ring-relative-gap}
\end{align}
Thus the relative difference vanishes as $S$ grows. The absolute
difference need not vanish. With only uniform propagation delay
$p$, the latency budget is at most $2(R-1)p$; finite slices and
startup costs add bounded terms.

The service guarantee requires bounded slice size and scheduling
latency. Under a $B_i/K$ share, a slice can take $K\sigma/B_i$
to transmit. Processing costs proportional to data volume, or a
compute or memory throughput bottleneck, must instead enter the
sustained-rate model.

\subsection{Interpretation for the testbed}
\label{app:ring-testbed}

In both testbed experiments the slow links are the OCS links, and the
compared placements differ only in how many a ring contains: four or
five in the six-GPU rings of \S\ref{app:testbed-six-placements}, four or
two in the
four-GPU rings of \S\ref{app:testbed-experiment-1}. Their near-equality at
large message sizes is consistent with
Eq.~\ref{app:ring-completion}: all share the same bottleneck
service term, and only startup and pipeline completion differ.
The observation alone does not establish the forwarding granularity
or exclude another common throughput bottleneck.

Using the link rates of \S\ref{sec:rfold-testbed} as nominal per-direction
rates,
\begin{align}
  B_s^{\mathrm{nom}}&=100\,\mathrm{Gb/s}=12.5\,\mathrm{GB/s}, \notag\\
  B_f^{\mathrm{nom}}&=512\,\mathrm{Gb/s}=64\,\mathrm{GB/s}.
  \label{app:ring-testbed-rates}
\end{align}
For the two ring sizes, Eq.~\ref{app:ring-completion} gives
$T_N(S)=5S/(3B_s)+\epsilon_N(S)$ for $R=6$, $N\in\{4,5\}$, and
$T_N(S)=3S/(2B_s)+\epsilon_N(S)$ for $R=4$, $N\in\{2,4\}$.
At ideal payload efficiency, $B_s=B_s^{\mathrm{nom}}$, the bandwidth
terms are $0.13981$ and $0.12583$\,ms per MiB of tensor data.
The fast-to-slow bandwidth ratio is $5.12$, yet swapping a fast link
for a slow one leaves the coefficient of $S$ unchanged: slow links
transmit concurrently, so the per-link rate $B_s$, not their number, is
the bottleneck.

If the tensor is split equally over two independent opposite
directions, each with $100$\,Gb/s available, each direction carries
half the data. The bandwidth coefficients then halve to
$0.069905$ and $0.062915$\,ms/MiB. This reduction requires independent directional
capacity; adding channels on the same constrained resource does
not double its bandwidth. These values are ideal service-time
coefficients, not fitted testbed latencies.

For quantitative comparison, use measured payload bandwidth
$B_s=\eta B_s^{\mathrm{nom}}$ in place of the nominal rate.
Within a fixed algorithm, protocol, and channel configuration, a practical fit is
\begin{equation}
  T_N(S)\simeq\alpha_N+\beta S,\qquad
  \beta=\frac{2(R-1)}{R D B_s},
  \label{app:ring-fit}
\end{equation}
where $D=1$ for one direction and $D=2$ for an equal split over
two independent directions. Fit the large-message data with a shared
slope and separate intercepts, then compare with a fit allowing
separate slopes. This tests common sustained throughput; intercept
differences describe additive latency. The measured slopes and
intercepts determine payload efficiency and latency constants.

\end{document}